\documentclass[%
 reprint,
 superscriptaddress,
 amsmath,amssymb,
 aps,
 prl,
floatfix,
]{revtex4-2}
\usepackage{amsmath,amssymb,bm,graphicx,xcolor}
\usepackage[hidelinks]{hyperref}
\usepackage{dcolumn}
\newcommand{\bk}{\mathbf{k}}
\newcommand{\bp}{\mathbf{p}}
\newcommand{\bq}{\mathbf{q}}
\newcommand{\bg}{\mathbf{g}}
\newcommand{\bR}{\mathbf{R}}
\newcommand{\s}{\sigma}
\newcommand{\w}{\omega}
\providecommand{\Tr}{\operatorname{Tr}}
\providecommand{\FS}{\mathrm{FS}}

\begin{document}
\title{Twist-selected triplet pairing in dilute superconductors}
\author{Andrew Klekovkin-Hardy}
\affiliation{Center for Computational Quantum Physics, Flatiron Institute, New York, New York 10010, USA}
\author{Matthew Albert}
\affiliation{Department of Physics, University of Toronto, 60 St. George Street, Toronto, ON, M5S 1A7 Canada}
\author{Valentin Cr\'epel}
\affiliation{Department of Physics, University of Toronto, 60 St. George Street, Toronto, ON, M5S 1A7 Canada}

\date{\today}

\begin{abstract}
We show how moir\'e superlattices can reshape the competition between singlet and triplet pairing in dilute superconductors. 
For electron-doped ZrNCl, a multiorbital random-phase approximation finds competing $d$-wave singlet and $f$-wave triplet channels, and the moir\'e favors the triplet by orders of magnitude.
This comes from three effects: symmetry suppresses $d$-wave pairing at low density, moir\'e umklapp components expose every singlet channel to the on-site repulsion that the triplet avoids, and the miniband van Hove singularity keeps the triplet pairing scale near that of the monolayer. 
The selection rules we identify apply to other point groups and valley positions, where they can lead to different outcomes, for instance suppressing all superconducting channels for pockets at the $M$ points.
These general principles turn twisting and gating into a handle on the pairing symmetry.
\end{abstract}
\maketitle

Repulsive interactions can favor unconventional superconductivity by stabilizing gaps that change sign in momentum space~\cite{Kohn1965, Scalapino2012, Maiti2013}.
Such gaps include odd-parity states, which can accommodate spin-triplet pairing.
Despite this possibility, triplet pairing has remained elusive, firmly established only in superfluid $^3$He~\cite{Leggett1975}, while the evidence in materials such as Sr$_2$RuO$_4$, UPt$_3$ and UTe$_2$ remains debated~\cite{Mackenzie2003, Pustogow2019, Joynt2002, Ran2019, Aoki2022}.
We propose a route to engineer triplet superconductivity by twisting, relying on robust, universal symmetry properties of moir\'e systems rather than a fine balance between interactions. 
\par
Moir\'e materials offer a way to control the competition between pairing channels~\cite{isobe2018unconventional,scheurer2020pairing,crepel2023topological,pangburn2024superconductivity,crepel2024spinon}.
Twisting two layers by an angle $\theta$ folds their bands into narrow minibands around the valleys~\cite{bistritzer2011moire, wu2019topological, devakul2021magic}, whose width and density of states are set by the twist angle.
Superconductivity in such bands has been found in magic-angle graphene~\cite{Cao2018} and in twisted WSe$_2$~\cite{Xia2025, Guo2025} and MoTe$_2$~\cite{Sun2026MoTe2}, even though the isolated layers do not superconduct.
In this work, we instead consider superconducting monolayers, where twisting reorganizes the states on which an existing intralayer pairing interaction acts.
This setting differs from twisted cuprate junctions, where the twist acts on the relative phase of two condensates~\cite{Can2021, Zhao2023, Zhu2021}, and from twisted ZrNCl near $30^\circ$, where an assumed $f$-wave attraction in each layer was predicted to yield a chiral topological $f\pm if'$ state~\cite{Zhou2023}.
\par
The selection relies on three properties of moir\'e bands.
The first is crystal point-group symmetry.
At low density, pairs form from states near the valley centers, where the symmetries that leave each valley invariant force some pairing channels to vanish.
Moir\'e bands enforce this dilute limit, since the carrier density at full filling of a miniband scales as the square of the twist angle.
The second is the moir\'e translation symmetry.
By breaking the lattice translations of the monolayer, the superlattice introduces umklapp processes that give the pairs a finite center-of-mass momentum.
Through these components, every singlet acquires an on-site amplitude and pays the local Coulomb repulsion, which triplets continue to avoid by antisymmetry.
The weight of these components grows as the twist angle decreases, and the angle can now be varied in-situ with the quantum twisting microscope~\cite{Inbar2023}.
Finally, tuning the moir\'e filling near one of the van Hove singularities (vHs) of the minibands increases the density of states to increase the pairing strength.
Both the filling and the position of the vHs can be tuned by gates~\cite{Wang2020, Knuppel2025, ryee2026site}, as used to reach superconductivity in twisted WSe$_2$~\cite{Wang2020, Xia2025, Guo2025}.\par
\begin{figure}
\centering
\includegraphics[width=\linewidth]{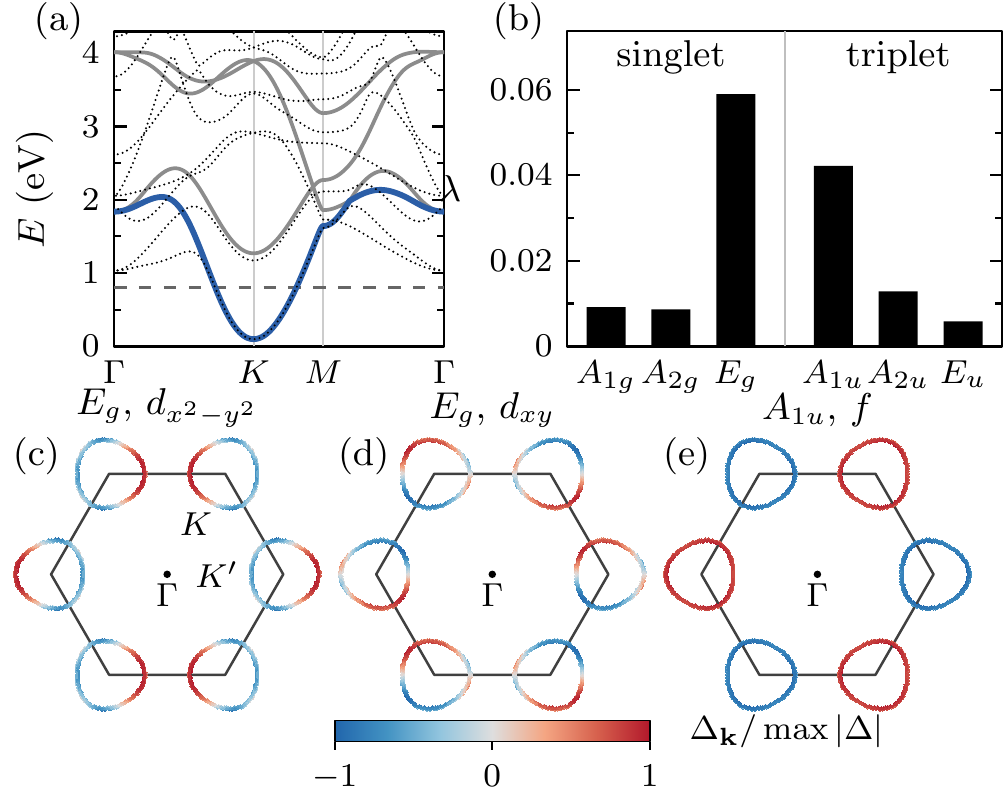}
\caption{Monolayer ZrNCl.
(a) Wannier interpolated bands (solid) over the DFT bands (dotted); the horizontal line marks $\mu=0.8$~eV, used in (b)-(e).
(b) Leading coupling $\lambda$ in each irreducible representation at $\mu=0.8$~eV.
(c)-(e) Gaps of the two $E_g$ singlet partners and the $A_{1u}$ triplet.}
\label{fig:bands}\label{fig:monolayer_gaps}
\end{figure}

ZrNCl is the most natural candidate to illustrate this mechanism.
This centrosymmetric band insulator has negligible spin-orbit coupling and, when doped by intercalation or ionic gating, superconducts at $T_c\approx10$-$15$~K with electron pockets at the corners $K$ and $K'$ of its hexagonal Brillouin zone (Bz)~\cite{Tou2000, Ye2010, Kasahara2015}, see Fig.~\ref{fig:monolayer_gaps}a.
Gated samples remain superconducting down to densities where pairing enters the BCS-BEC crossover~\cite{Nakagawa2021}, the most dilute regime a superconductor can reach.
Twisted ZrNCl bilayers would thus combine dilute superconductivity with a sizable moir\'e band reconstruction~\cite{nakatsuji2025high}, the two main ingredients for our theory. \par
The pairing symmetry of ZrNCl remains disputed, with proposals for a $d$-wave singlet~\cite{Kuroki2010} and an $f$-wave triplet~\cite{Crepel2021spintriplet}, making it an ideal candidate for exploring these selection rules. 
Threefold rotation forces the chiral $d$-wave gap to vanish at the valley center, while the $f$-wave gap remains finite, so dilution and umklapp both oppose the $d$-wave singlet and favor the $f$-wave triplet.

\par

\paragraph{Channel selection by superlattice projection --}
For a smooth, short-range pairing vertex in a monolayer, momentum folding by a superlattice imposes selection rules on pairing channels in the moir\'e regime, where gating enables reaching fractional miniband fillings that are extremely dilute from the monolayer's point of view.
At moir\'e filling $\nu$ and twist angle $\theta$, the corner of the moir\'e Bz is $k_\theta=(8\pi/3a)\sin(\theta/2)$ and the carrier density is $n\sim\nu\theta^2/a^2$, with $a$ the monolayer lattice constant.
Experimentally, densities reached by electronic gating fall in the $10^{12}$-$10^{13}$~cm$^{-2}$ range and correspond to Fermi energies of only a few to tens of meV for typical semiconductors. 

\par

At these low densities, the symmetry of the monolayer pairing channels governs their projection onto the moir\'e bands.
The point group of ZrNCl is $D_{3d}=D_3\times\{1,I\}$, where inversion separates even singlet ($g$) from odd triplet ($u$) channels.
Following the usual angular-momentum classification, we label the irreducible representations $s=A_{1g}$, $(p_x,p_y)=E_u$, $(d_{xy},d_{x^2-y^2})=E_g$ shown in Fig.~\ref{fig:monolayer_gaps}c-d, $f_1=A_{1u}$ shown in Fig.~\ref{fig:monolayer_gaps}e, $f_2=A_{2u}$, and $i=A_{2g}$.
\par
To see how these channels project onto the moir\'e bands, we start from the monolayer Fermi pockets at $\pm\mathbf K$ and decompose the Cooper vertex into channels, $V=\sum_\gamma g_\gamma V^\gamma$ with $V^\gamma(\bk,\bk')=\sum_m f_{\gamma m}(\bk)f^*_{\gamma m}(\bk')$ built from the basis functions $f_{\gamma m}$ of $\gamma$.
In a bilayer twisted by $\theta$, a miniband state at momentum $\bk$ of the moir\'e Bz is a superposition of layer states at $\mathbf K_\ell+\bk+\bg$, with $\mathbf K_\ell$ the valley center of layer $\ell$, $\bg$ a moir\'e reciprocal vector, and amplitudes $\phi_{\ell\bg}(\bk)$.
Its time-reversed partner is the same superposition of $-(\mathbf K_\ell+\bk+\bg)$.
A Cooper pair formed from the two contains monolayer pairs whose electrons are drawn from plane waves differing by a moir\'e reciprocal vector $\bp$, which the superlattice absorbs as a total pair momentum, and since the monolayer interaction conserves $\bp$, the projected vertex (End Matter, Sec.~\ref{moire_appendix}) decomposes as $V_M=\sum_\gamma g_\gamma V^\gamma_M$, with
\begin{align}\label{eq:channelvertex}
 V^\gamma_M(\bk,\bk') &= \mathcal N\sum_{\ell,m,\bp} F^{(\ell)}_{\gamma m,\bp}(\bk)\,F^{(\ell)*}_{\gamma m,\bp}(\bk'),\\
 F^{(\ell)}_{\gamma m,\bp}(\bk) &= \sum_{\bg}\phi_{\ell\bg}(\bk)\,\phi^*_{\ell,\bg+\bp}(\bk)\, f^{(\ell)}_{\gamma m}\big(\mathbf K_\ell+\bk+\bg+\tfrac{\bp}{2}\big), \notag
\end{align}
where $f^{(\ell)}_{\gamma m}$ are the basis functions in the frame of layer $\ell$ and $\mathcal N$ fixes the cell normalization.
Starting from this pairing vertex, describing the attraction present in the monolayer projected onto the moiré band structure, we now describe the three effects that govern the competition between the various moiré channels. 
\par
\noindent\textit{Dilution:}
To leading order in the moir\'e potentials and tunneling, the largest terms of Eq.~\eqref{eq:channelvertex} are the direct ones, $\bp=0$, in which the pair carries no moir\'e momentum, and the amplitudes reduce to the weights $w_{\ell\bg}=|\phi_{\ell\bg}|^2$ of the Bloch state on each plane wave.
Projection thus averages each monolayer channel over the momenta sampled by the minibands, and channel selection comes from whether, and how fast, symmetry forces the form factors to vanish at the valley center. \par
For instance, the chiral basis of the $E$ doublets transforms as $f_{E,m}(C_3^j\mathbf K)=\omega^{mj}f_{E,m}(\mathbf K)$ with $\omega=e^{2\pi i/3}$ and $m=\pm1$.
Since $C_3\mathbf K\equiv\mathbf K$, symmetry forces $f_{E,m}$ to vanish at the valley center, and its expansion starts at linear order.
The positive, $C_3$-symmetric weights $w_{\ell\bg}$ cannot undo this cancellation, so $F^{(\ell)}_{E,m,0}=O(ak_\theta)\propto\theta$ at generic points of the moir\'e Bz.
The $p$- and $d$-wave vertices containing two basis functions in Eq.~\eqref{eq:channelvertex} are thus suppressed as $\theta^2$.
The $A_2$ channels ($f_2$ and $i$), odd under the twofold axes of $D_3$ along $\Gamma$-$K$ that also fix the valley center, start at third order and are suppressed as $\theta^6$.
Only $s$ and $f_1$ remain unsuppressed, because they interfere constructively under every operation that fixes $\mathbf K$, where their basis functions are in fact extremal.
An attractive $A_{1g}$ or $A_{1u}$ channel can therefore overtake a leading monolayer $E$ channel as the twist decreases.
The difference between the two $f$-wave channels is reflected in their nodal lines. $f_1$ has nodes along $\Gamma$-$M$, while $f_2$ has nodes along $\Gamma$-$K$ that includes the Fermi pockets.

\par

Symmetry does not separate $s$ from $f_1$, which differ only in parity, but the on-site repulsion does.
In the dilute limit, the Fermi energy falls below the phonon energies, retardation no longer renormalizes the repulsion, and the local $s$-wave pays it in full while the $f_1$ triplet avoids it by fermionic antisymmetry.
Our static interaction has no retardation at any density and penalizes the $s$-wave by the full on-site repulsion throughout.
\par

\begin{figure}
    \centering
    \includegraphics[width=0.99\linewidth]{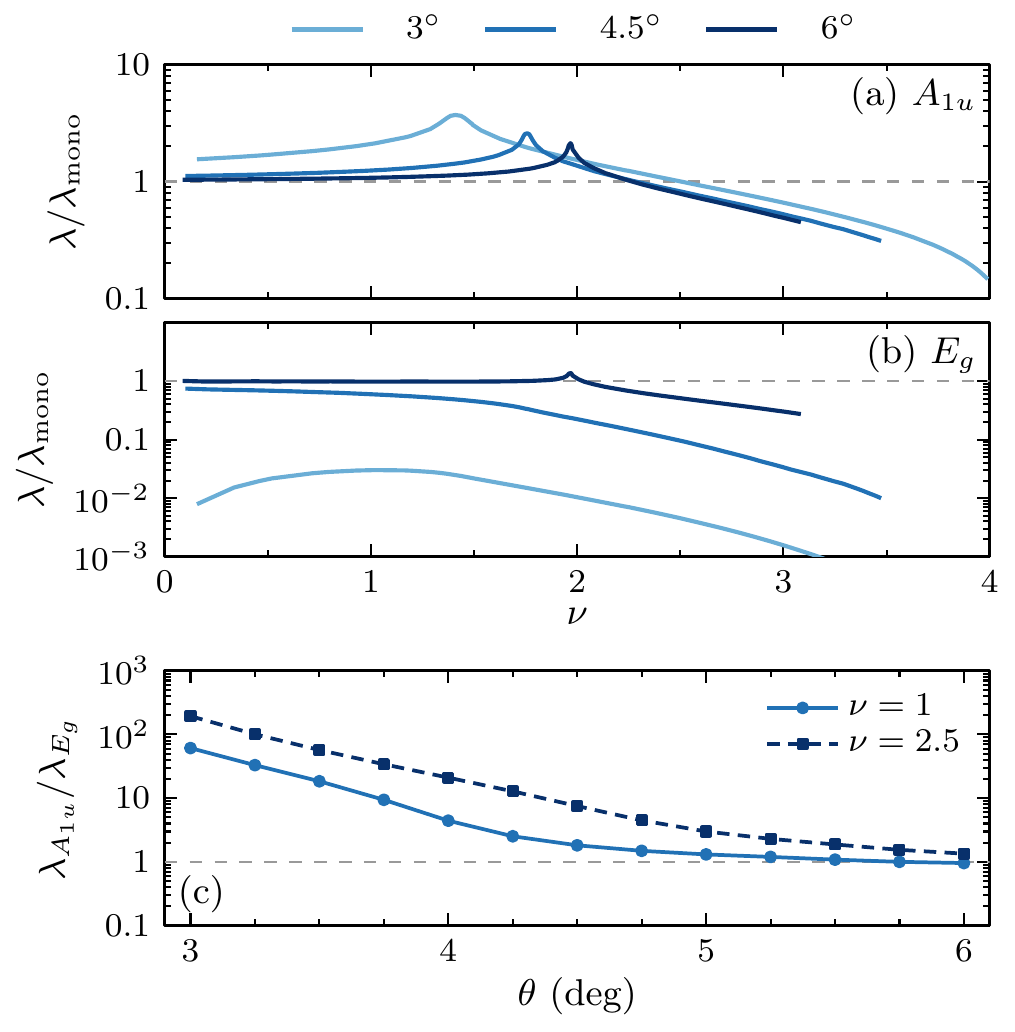}
\caption{Effects beyond dilution.
(a),(b) Moir\'e coupling divided by the matched-density monolayer coupling for the $A_{1u}$ triplet and $E_g$ singlet, using the same RPA vertex at $3^\circ$, $4.5^\circ$ and $6^\circ$.
Unity marks the monolayer reference.
(c) Triplet-to-singlet ratio of couplings expected from the moir\'e reconstruction alone, versus twist angle at fixed fillings: the ratio of panel (a) to panel (b), multiplied by $\lambda_{A_{1u}}/\lambda_{E_g}$ of the monolayer.
The triplet leads above one and the singlet below.}
    \label{fig:control}
\end{figure}

\noindent\textit{ Density of states:}
The rules above are not specific to the moir\'e.
A monolayer gated to the same density has pockets of radius $k_F\sim\sqrt n\sim\sqrt\nu\,k_\theta$ and loses its $E$ and $A_2$ channels in the same way, but with the constant density of states of its parabolic band, its pairing scale collapses, $T_c\propto\sqrt{E_F}\,e^{-1/\lambda}\propto\theta$ at fixed coupling (Supplemental Material, Sec.~\ref{app:dilute}).
The interlayer tunneling hybridizes the pockets of the two layers and makes the lowest band heavier, increasingly so as the twist decreases, since the moir\'e couplings become stronger than the bare kinetic energy.
Being two-dimensional, the minibands moreover always carry a vHs at a filling that a gate can reach.
For both reasons, the density of states at the Fermi level is boosted well above its monolayer value, which raises the coupling $\lambda$.
The gain in the exponential factor of $T_c$ outweighs the $\sqrt{E_F}$ reduction of the prefactor and keeps $T_c$ comparable to that of the undiluted monolayer, as the calculation below confirms (Fig.~\ref{fig:control}c).
\par
\noindent\textit{Moir\'e umklapp pairs:}
While band reconstruction sustains the pairing scale, the remaining $\bp\neq0$ terms of Eq.~\eqref{eq:channelvertex} further distinguish singlets from triplets.
These terms describe the moir\'e umklapp components of the pairs, which a monolayer lacks, and their relative momenta also remain near the valley center.
What they add is a center-of-mass motion of the pair, so that its total angular momentum is now shared between relative and center-of-mass motion and a given winding can be achieved in several ways: a moir\'e $d$-wave pair can contain a monolayer $d$-wave component with no center-of-mass winding, as well as a local $s$-wave component whose center of mass winds around the moir\'e cell, the latter being the phase acquired by $F_{s,\bp}$ as $\bp$ runs over its $C_3$ orbit.
Conversely, a monolayer $d$-wave spreads over all moir\'e channels.
The local $s$-wave component gives every singlet an on-site amplitude that pays the repulsion, the $d$-wave included, while fermionic antisymmetry cancels this local penalty in the odd-parity triplets.
Section~\ref{app:umklapp} of the End Matter formalizes this argument.
The umklapp vectors have length $|\bp|\sim k_\theta\propto\theta$, and the weight of these components, $|\phi_{\bg\neq0}|^2$, grows as the moir\'e potentials and tunneling become stronger relative to the kinetic energy $\hbar^2k_\theta^2/2m^*\propto\theta^2$: as the twist decreases, the umklapp vectors shorten, their weight grows, and the singlets are exposed more and more to the short-range repulsion.

\textit{Competing pairing channels in monolayer ZrNCl.}--%
We now test these mechanisms using a microscopic calculation for electron-doped ZrNCl.
ZrNCl has negligible spin-orbit coupling and superconducts in an unusual dome~\cite{Taguchi2006,Tou2000,Tou2005,Takano2008,Kitora2007,Kasahara2015}, but its pairing symmetry is not fully determined~\cite{Kuroki2010,Crepel2021spintriplet}.
Moreover, it reaches the dilute limit considered here, as gated samples superconduct down to about $10^{13}$~cm$^{-2}$ ~\cite{Nakagawa2021}.
This is the nonretarded regime in which the on-site repulsion decides the $s$/$f_1$ competition in favor of the triplet, and in which a nonretarded attraction can sustain pairing as the Fermi energy approaches the pair-binding scale, providing a route toward the BCS-BEC crossover observed in dilute ZrNCl~\cite{Nakagawa2021}.
To show that moir\'e effects reorganize the competition between superconducting channels, we compute the monolayer pairing vertex, solve the linearized gap equation on the monolayer scale, then project the vertex onto the moir\'e bands and recompute the gap equation. \par
We describe monolayer ZrNCl with a Wannier Hamiltonian obtained by projecting the two active $d$ orbitals, $d_{xy}$ and $d_{x^2-y^2}$, of each Zr atom of the honeycomb lattice onto the lowest conduction bands (Fig.~\ref{fig:bands}a and Supplemental Material, Sec.~\ref{app:electronic}),
\begin{equation}
 H_0=\sum_{\bk,ab,\sigma}
 c^\dagger_{\bk a\sigma}
 [h_{ab}(\bk)-\mu\delta_{ab}]c_{\bk b\sigma},
 \label{eq:h0}
\end{equation}
which is diagonalized by the Bloch states $h(\bk)u_{n,\bk}=\epsilon_n(\bk)u_{n,\bk}$, and where $a,b$ label the four orbitals of the unit cell.
The active band is the lowest conduction band, with its minimum $\epsilon_{\min}\simeq0.1$~eV at $K$ and $K'$ and a full width of $2$~eV. 
We screen the local Hubbard-Kanamori interaction of Eq.~\eqref{eq:kanamori} on each Zr atom within the RPA (Supplemental Material, Sec.~\ref{app:rpa}), using $U=6.5$~eV, $J=U/4$, $U'=U-2J$ and $J'=J$ at every filling.
This value lies between the constrained-RPA estimate of the on-site interaction, $U\approx3$~eV, and the unscreened value of about $10$~eV, and places the model near a $\bq=0$ spin Stoner instability (Supplemental Material, Sec.~\ref{app:interaction}). \par
The resulting singlet and triplet vertices $\Gamma^\eta(\bq)$ of Eq.~\eqref{eq:vertices}, with $\eta=s,t$, contain the bare interaction and the exchange of spin and charge fluctuations.
Projected onto the active band, they give
\begin{equation}
 V_\eta(\bk,\bk')=\sum_{pq}\Gamma^\eta_{pq}(\bk-\bk')
 \langle u_{\bk}|M_p|u_{\bk'}\rangle\langle\bar u_{\bk}|M_q|\bar u_{\bk'}\rangle,
 \label{eq:bandvertex}
\end{equation}
with $u_{\bk}$ the active-band Bloch vector, $\bar u_{\bk}$ its time-reversed partner, and $M_q$ a basis of Hermitian on-site bilinears (Supplemental Material, Sec.~\ref{app:rpa}). 
At the onset of pairing, the linearized gap equation on Fermi surface points $\bk_i$ with weights $\rho_i$ is (Supplemental Material, Sec.~\ref{Gorkov})
\begin{equation}
 \lambda_\alpha\Delta_\alpha(\bk_i)
 =-\sum_j V_\eta(\bk_i,\bk_j)\rho_j\Delta_\alpha(\bk_j).
 \label{eq:lge}
\end{equation}
The largest $\lambda_\alpha$ gives the leading channel, labeled by the irreducible representation with the largest weight, and sets the pairing onset through $\lambda_\alpha L(T_{\rm pair})=1$, where $L(T)$ is the Cooper energy integral for the chosen interaction window (Supplemental Material, Sec.~\ref{app:dilute}). 
We denote the calculated onset by $T_{\rm pair}$ to distinguish it from the phase-ordering temperature.
\par
We find that in the monolayer, a $d$-wave singlet ($E_g$) and an $f$-wave triplet ($A_{1u}$) compete as filling increases (Figs.~\ref{fig:monolayer_gaps} and~\ref{fig:monolayer_Tc}). 
The $E_g$ doublet admits a chiral $d_{x^2-y^2}\pm id_{xy}$ combination, but the linearized equation does not select a combination within the doublet.
The $A_{1u}$ channel is the $f$-wave harmonic $\sum_{j=1}^{3}\sin(\bk\cdot\mathbf a_j)$, with $\mathbf a_j$ three nearest-neighbor lattice vectors related by $C_3$.
The triplet remains weak at low filling but comes within $12\%$ of the singlet at $\mu=0.9$~eV, as the band departs from its quadratic bottom (Fig.~\ref{fig:monolayer_Tc}).
These densities, a few $10^{14}$~cm$^{-2}$, lie two orders of magnitude above those of the moir\'e bands, comparable to those reached by ionic gating in experiments~\cite{Nakagawa2021}. 
\par
The spin Stoner factor (Eq.~\eqref{eq:stoner} in Supplemental Material, Sec.~\ref{app:interaction}) peaks at $\bq=0$, where it reaches about $0.9$ at $\mu=0.9$~eV, where the leading mode is  the out-of-phase spin density of the two Zr atoms of a slab, uniform in the plane and antiparallel between them.
Inversion combined with time reversal gives every band state equal weight on both Zr atoms, so this staggered mode has no forward-scattering matrix element on the Fermi surface.
This symmetry implies that the spin-fluctuation repulsion in the singlet vertex increases across each pocket, which makes attractive a gap that winds once about the valley center, the $E_g$ $d$-wave, whose coupling comes almost entirely from scattering within a valley.
The same fluctuations attract the triplet both within and between the valleys, but an odd-parity gap must change sign between $K$ and $K'=-K$, so the intervalley attraction cancels most of the intravalley gain and leaves $A_{1u}$ just below $E_g$.
No intervalley nesting instability competes with the $\bq=0$ mode. 
The bare response at the wave vector connecting $K$ and $K'$ is no larger than at $\bq\to0$, and the orbital content of the valley states leaves only a weakly interacting channel to scatter between them (Supplemental Material, Sec.~\ref{app:electronic}).

\begin{figure*}
\centering
\includegraphics[width=\textwidth]{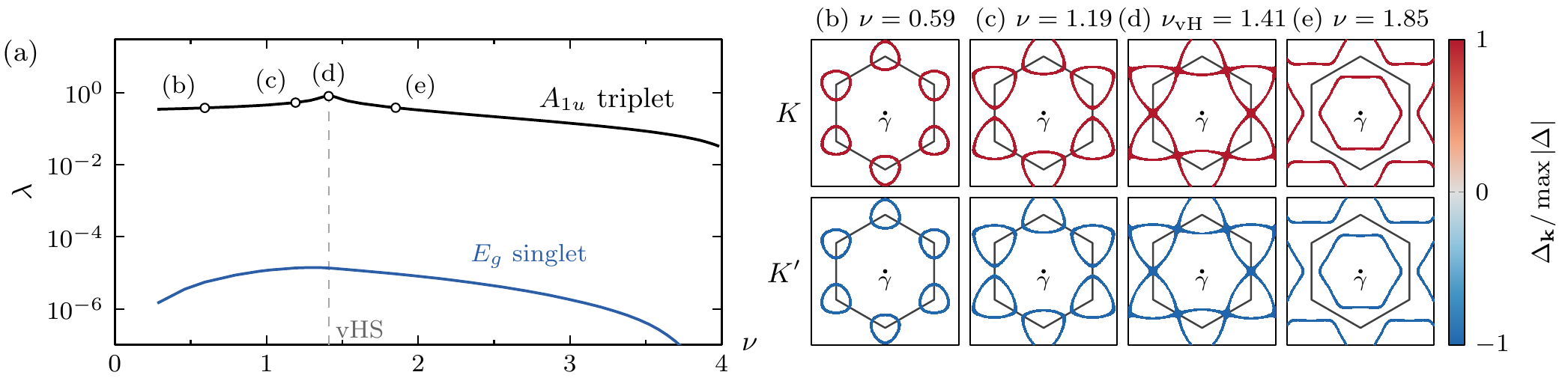}
\caption{The lowest moir\'e band at $\theta=3^\circ$.
(a) Coupling $\lambda$ of the $A_{1u}$ triplet and of the $E_g$ singlet as a function of filling $\nu$, with the vHs marked.
(b)-(e) The triplet gap $\Delta_\bk$ on the $K$ and $K'$ Fermi surfaces at the fillings marked in (a).}
\label{fig:moire_Tc}
\end{figure*}

\begin{figure}[!tbp]
    \centering
\includegraphics[width=0.99\linewidth]{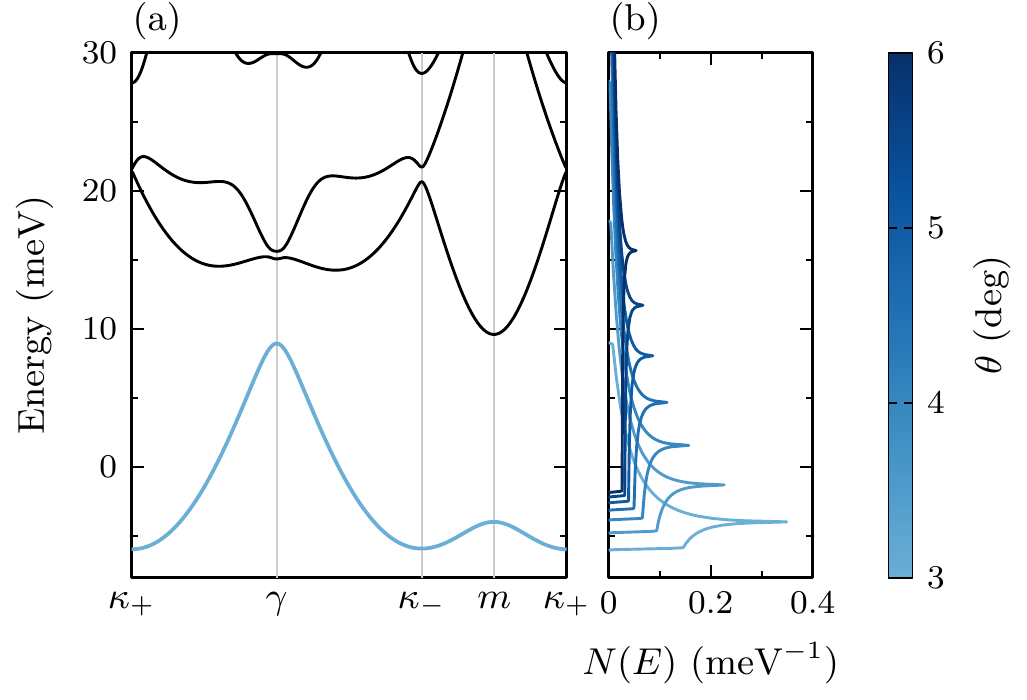}
\caption{Moir\'e bands of twisted ZrNCl along $\kappa_+$-$\gamma$-$\kappa_-$-$m$-$\kappa_+$.
(a) All bands at $\theta = 3^\circ$, with the lowest band in the color of that angle.
(b) Density of states of the lowest band for $\theta = 3^\circ$-$6^\circ$ in $0.5^\circ$ steps, on the same energy axis.}
    \label{fig:moire_bands}
\end{figure}

\textit{Triplet selection in moir\'e ZrNCl.}--%
We project the vertex of Eq.~\eqref{eq:bandvertex} onto the moir\'e bands of twisted bilayer ZrNCl through Eq.~\eqref{eq:channelvertex}, with the amplitudes $\phi_{\ell\bg}(\bk)$ obtained from a continuum model~\cite{wu2019topological,albert2026moir}, whose parameters are obtained in End Matter, Sec.~\ref{moire_appendix}, for $\theta=3^\circ$-$6^\circ$ (Fig.~\ref{fig:moire_bands}).
We compute the screening once for the monolayer at $\mu=0.9$~eV and hold the resulting interaction fixed when projecting onto the dilute states.
This choice sets the coupling strength, while the selection follows from the valley form factors and umklapp components of Eq.~\eqref{eq:channelvertex}.
We then solve Eq.~\eqref{eq:lge} with $V_\eta\to V_M$ on the Fermi surface of the lowest moir\'e band, which holds up to four electrons per moir\'e cell, $\nu$,  and carries a vHs at $\nu_{\rm vH}$ where its Fermi surface changes from separate pockets to a connected network (Fig.~\ref{fig:moire_Tc}).

In all regimes that we studied, we observe that moir\'e effects reverse the monolayer ordering.
The $A_{1u}$ triplet ($f_1$) leads throughout the filling range studied, while the $E_g$ singlet ($d$-wave), which dominates the monolayer, is suppressed by orders of magnitude (Fig.~\ref{fig:moire_Tc}).
The $A_{2u}$ triplet, already weak in the monolayer, falls as $\theta^6$.
The triplet gap is nearly uniform on each valley, and changes sign between $K$ and $K'$, a form it keeps through the change of Fermi-surface topology at $\nu_{\rm vH}$ (Fig.~\ref{fig:moire_Tc}b-e).
Figure~\ref{fig:control} isolates the moir\'e-specific effects by dividing the moir\'e couplings by those of a monolayer at the same density per layer with the same vertex, so that dilution alone gives one.
With the fixed couplings of Supplemental Material, Sec.~\ref{app:dilute}, the moir\'e band raises the triplet and the singlet by the same factor and reproduces the dilute-monolayer selection.
With the first-principles vertex, the $d$-wave falls further in Fig.~\ref{fig:control}b, by a few tens of percent at $6^\circ$ and by two orders of magnitude at $3^\circ$.
This penalty comes entirely from the umklapp pairs, without which the two vertices give moir\'e $d$-wave couplings in the same ratio as on the monolayer Fermi surface, at every angle and filling (End Matter, Sec.~\ref{app:umklapp}).
At $3^\circ$, dilution and umklapp thus contribute comparably to the removal of the $d$-wave, the former through the small size of the pockets, $ak_F<0.1$ at the vHs against order one at the monolayer densities, the latter through the growing weight of umklapp components in the miniband states as the twist decreases.\par
The moir\'e bands also strengthen the triplet.
Since the $A_{1u}$ form factor is largest at the valley centers, dilution alone roughly doubles the triplet coupling relative to the monolayer.
The interlayer tunneling makes the band heavier by a few percent at $6^\circ$ and by about half at $3^\circ$, and raises the triplet coupling in Fig.~\ref{fig:control}a by the same factor across the band. Near the vHs, the enhanced density of states adds a further factor of a few (Fig.~\ref{fig:fixed_g_twist} in Supplemental Material, Sec.~\ref{app:dilute}), visible as narrow peaks in Fig.~\ref{fig:control}a.
With an interaction acting within $15$~meV of the Fermi level, of the order of the spin-fluctuation energy, the triplet pairing onset reaches about $20$~K at the vHs, on the scale of the monolayer transition temperature, and a few kelvin at lower fillings (Fig.~\ref{fig:fixed_g_twist} in Supplemental Material, Sec.~\ref{app:dilute}).
At fixed filling, the onset grows as the twist decreases, following the flatter band, while at the vHs the smaller Fermi energy offsets the larger coupling and the onset is nearly independent of angle; smaller angles, where tunneling becomes comparable to the moir\'e kinetic energy, should further strengthen the triplet.
\par 
Figure~\ref{fig:control}c shows when reconstruction alone reverses the monolayer ordering. 
Above one, the triplet leads, whereas below one, the singlet wins back. At $6^\circ$, the result is close to one, so the weak singlet in the full calculation is a consequence of dilution.
As the twist decreases, tunneling admixes umklapp components into the pocket states. 
The singlet loses more than an order of magnitude while the triplet gains, and below about $4^\circ$ the triplet leads.
Finally, the limit $\theta\to0$ depends on what is held fixed: at fixed filling the density $n=\nu/\Omega_M$ vanishes as $\theta^2$ and the moir\'e connects to the bottom of the monolayer band, whereas at fixed density the number of filled moir\'e bands grows as $\theta^{-2}$, the Fermi level stays near the monolayer Fermi surface, and the monolayer competition returns.

\textit{Discussion.}--%
We have shown how twisting reshapes the competition between singlet and triplet pairing in dilute ZrNCl.
The matched-density comparison separates the effects responsible: dilution suppresses the $d$-wave form factor, moir\'e umklapp exposes singlets to an on-site penalty through finite-momentum pair components, and band flattening enhances the surviving coupling.
Together, these effects favor the $A_{1u}$ triplet in the lowest moir\'e band over the angles and fillings studied, with a pairing onset on the scale of the monolayer transition temperature at a hundredth of its density.
The symmetry-based selection rules are independent of the RPA approximation or the particular vertex used here.
The symmetry-enforced zeros apply to smooth interactions that are short-ranged compared with the distance between carriers.
\par
The same rules apply to other point groups and valley positions, with different outcomes.
For pockets at the $M$ points, as in SnSe$_2$~\cite{Zeng2018,Wu2019} and TiSe$_2$~\cite{Morosan2006}, the little group $C_{2h}$ of each valley contains inversion, which suppresses all odd channels by at least $\theta^2$, while each pocket keeps the component of the $E_g$ doublet that interferes constructively under its little group and loses the other as $\theta^4$.
Dilution alone would thus favor singlets in an $M$-valley superlattice, with the on-site repulsion favoring the $d$-wave, which avoids it by changing sign between the three pockets.
Moir\'e umklapp, however, exposes this $d$-wave to the on-site repulsion as well.
A repulsion-driven superconductor with $M$ pockets is therefore expected to lose all of its channels upon twisting.
Doped transition-metal dichalcogenides offer further candidates, although broken inversion and Ising spin-orbit coupling in MoS$_2$ require an analysis of spin-split valleys.
The dilution part of the argument also applies to gated monolayer ZrNCl, whose most dilute superconducting samples already have $ak_F\approx0.2$~\cite{Nakagawa2021} and should favor the triplet over the $d$-wave singlet, at a lower $T_c$.
\par
Spin susceptibility, upper critical fields, and probes of time-reversal symmetry could jointly distinguish these candidate states.
With negligible spin-orbit coupling, a triplet $\mathbf d$-vector that reorients perpendicular to the field would preserve the spin Knight shift below $T_c$.
An in-plane upper critical field above the weak-coupling Pauli limit would also support triplet pairing, without the Ising spin-orbit mechanism relevant to MoS$_2$~\cite{Lu2015,Saito2016}.
If the monolayer $E_g$ state is chiral and the moir\'e triplet preserves time reversal, a loss of a Kerr signal upon twisting would support this change of state.
Since the triplet gap is nearly uniform on each Fermi surface and changes sign only between the valleys (Fig.~\ref{fig:moire_Tc}), specific heat and penetration depth would probe a full gap, while intervalley processes, such as atomic-scale disorder or phase-referenced quasiparticle interference, could probe its sign change.
Twisting superconducting layers can thus tune the competition between pairing channels through their symmetry and valley structure, by superlattice engineering and gating rather than by chemistry.

\begin{acknowledgments}
We thank A. Millis and T. Soejima for helpful discussions.
This work was funded by the Natural Sciences and Engineering Research Council of Canada (NSERC), Discovery Grant RGPIN-2026-07726 and Discovery Launch Supplement DGECR-2026-00075, and a 2025-2026 Connaught New Researcher Award from the University of Toronto’s Connaught Fund.
This research was made possible in part through support from Compute Ontario (computeontario.ca) and the Digital Research Alliance of Canada (alliancecan.ca), through the rrg-vcrepel Research Group Resources allocation (RRG 2026).
MA is supported through the Ontario Graduate Scholarship (OGS).
The authors acknowledge the use of AI tools Claude Opus 5.5, Fable 5.2, and ChatGPT Astra 6.2 for assistance with coding and producing the figures. 
All AI-assisted results were independently verified by the authors, who take full responsibility for the content of this work.
Flatiron Institute is a division of the Simons Foundation.
\end{acknowledgments}

\bibliography{aps}
\clearpage
\onecolumngrid
\section*{End Matter}
\twocolumngrid
\setcounter{secnumdepth}{2}
\setcounter{section}{0}
\renewcommand{\thesection}{\Roman{section}}
\renewcommand{\thesubsection}{\thesection.\Alph{subsection}}
\makeatletter
\renewcommand{\p@subsection}{}
\makeatother
\renewcommand{\theHsection}{em.\arabic{section}}
\section{Continuum model pairing}
\label{moire_appendix}
We construct a Bistritzer-MacDonald-type continuum model~\cite{bistritzer2011moire,wu2019topological,albert2026moir} by coupling the low-energy valley states of two rotated layers, and consider twist angles between $3^\circ$ and $6^\circ$.
In this model, each layer contributes a parabolic conduction band around its valley $K_l$, with an effective mass $m^*=0.59\,m_e$ extracted from first-principles calculations.
The layers are subject to intralayer moir\'e potentials with first harmonic amplitudes $V_1=0.226$~meV and $V_2=0.639$~meV in layers 1 and 2, and are coupled by an interlayer tunneling $w=7.66$~meV at the three momenta $\bq_j$, $|\bq_j|=k_\theta=8\pi\sin(\theta/2)/3a$, that connect the valley centers of the two layers.
In the layer basis, the Hamiltonian has the block form
\begin{equation}
 H_M(\bk)=\begin{pmatrix}
 h_1(\bk)+\mathcal V_1 & \mathcal T^\dagger\\
 \mathcal T & h_2(\bk)+\mathcal V_2
 \end{pmatrix},
 \label{eq:bm_continuum}
\end{equation}
where $h_l$ is diagonal in plane-wave momentum, with entries $\hbar^2|\bk-\mathbf Q_l|^2/(2m^*)$.
We retain the three $C_3$-related interlayer transfers $\bq_j$ and the intralayer reciprocal vectors generated by their differences.
The intralayer Fourier coefficients have amplitudes $V_l$ and phases $\psi_1=-0.23$ and $\psi_2=0.53$ radians.
Writing $\mathbf b_1=\bq_2-\bq_1$ and $\mathbf b_2=\bq_3-\bq_1$, we retain $n_1\mathbf b_1+n_2\mathbf b_2$ with $-4\leq n_1,n_2\leq4$, giving $81$ plane waves per layer.
We diagonalize this Hamiltonian on the moir\'e momentum grid and project the pairing vertex onto its lowest band with the other valley related by time reversal.
The representation labels used for the bilayer refer to the projected monolayer channels and their in-plane momentum symmetry, rather than assuming that the twist preserves monolayer inversion.\par
At $\theta=0$, the model reduces to an aligned bilayer, whose bands are those of the monolayer split by the interlayer tunneling.
We also focus on the vHs at the Lifshitz transition when the Fermi surface of the lowest band changes from separate pockets to a single contour around $\gamma$.
The triplet gap retains its form through this change, remaining nearly uniform on each Fermi surface, with a sign change between the valleys (Fig.~\ref{fig:moire_Tc}).
We compute the RPA screening for the monolayer and project it into the moir\'e bands.
The moir\'e results therefore describe a fixed interaction acting on dilute states.
Upon twisting, the monolayer states (denoted by the second quantized operator $c$) are reorganized by the unitary transformation
\begin{equation}
c_{\bp + \bg, \s, l} = \sum_{n} U_{l, \bg}^{n,(\bp, \s)} \gamma_{ n,\bp, \s},
\label{eq:moirestate}
\end{equation}
into the moire basis operators $\gamma$,
where $l$ labels the layer, $\bg$ is a moir\'e reciprocal lattice vector, and $\bp$ now lies in the moir\'e Bz with a moir\'e band index $n$.
In terms of these states, the pairing interaction for the lowest moir\'e band takes the form
\begin{equation}
H_{\rm int}^{\rm moir\acute e} = \sum_{\bp, \bp'} V^M(\bp, \bp') \gamma^\dagger_{\bp, \uparrow} \gamma^\dagger_{-\bp, \downarrow} \gamma_{-\bp', \downarrow} \gamma_{\bp', \uparrow}.
\label{effective_moire_interaction}
\end{equation}
\subsection{Monolayer vertex on a shell}
We must evaluate Eq.~\eqref{effective_moire_interaction} at arbitrary momenta within a few $k_\theta$ of the valley center.
We therefore represent each $V_\eta$ in the most general form allowed by the point group on the shell $\{\bm\delta_a\}$, which consists of the origin and the six nearest-neighbor lattice vectors,
\begin{equation}
 V_\eta(\bp,\bp')=\sum_{ab}e^{i\bp\cdot\bm\delta_a}C^\eta_{ab}
 e^{-i\bp'\cdot\bm\delta_b},\qquad
 C^\eta=\sum_\alpha c^\eta_\alpha C_\alpha.
 \label{eq:shell}
 \end{equation}
The matrices $C_\alpha$ span the couplings that commute with $C_{6v}$ on the shell.
\par
\subsection{Effective pairing interaction}
Substituting Eq.~\eqref{eq:moirestate} into the pairing interaction of the bilayer gives the singlet and triplet parts of the vertex in Eq.~\eqref{effective_moire_interaction},
\begin{align}
 V^M_\eta(\bp,\bp')={}&\mathcal N_\eta\sum_{l}
 \sum_{\bg_1\bg_2\bg_3\bg_4}\delta_{\bg_1+\bg_2,\bg_3+\bg_4}\notag\\
 &\times\big[U^{(\bp,\uparrow)}_{l,\bg_1}U^{(-\bp,\downarrow)}_{l,\bg_2}\big]^*
 \notag\\[-2pt]
 &\times V^{(l)}_\eta\Big(\bp+\tfrac{\bg_1-\bg_2}{2},
 \bp'+\tfrac{\bg_4-\bg_3}{2}\Big)\notag\\
 &\times U^{(-\bp',\downarrow)}_{l,\bg_3}U^{(\bp',\uparrow)}_{l,\bg_4},
 \label{eq:veff}
\end{align}
where $V^{(l)}_\eta$ is the monolayer vertex of Eq.~\eqref{eq:shell} expressed in the crystal frame of layer $l$, and $\mathcal N_\eta$ accounts for cell and pair counting conventions.
When the pair carries no monolayer momentum, $\bg_2=-\bg_1$ and $\bg_3=-\bg_4$, and time reversal gives $U^{(-\bp,\downarrow)}_{l,-\bg}=[U^{(\bp,\uparrow)}_{l,\bg}]^*$.
We write $\phi_{l\bg, \sigma }(\bp)=U^{(\bp,\sigma)}_{l,\bg}$ for the amplitudes of the lowest band. 
Equation~\eqref{eq:veff} then reduces to the direct terms of Eq.~\eqref{eq:channelvertex}, in which each plane wave enters with the weight $w_{l\bg}=|\phi_{l\bg,\sigma}|^2$, so these terms average the monolayer vertex over the momenta sampled by the moir\'e wavefunctions.
\par
More generally, the two electrons of a pair can carry a total monolayer momentum equal to a moir\'e reciprocal vector, and from here on we write $\bk$ for the moir\'e momentum.
Each plane wave of layer $l$ is assigned the monolayer momentum $\bp_{lg}(\bk)=K_l+\bk-\mathbf Q_{lg}$, rotated into the crystal frame of that layer and scaled so that $K_l$ coincides with the monolayer zone corner.
The time reversed partner $T\psi_\bk$ lies in valley $K'$, with amplitudes $\phi^*_{l\bg',\sigma'}$ at $-\bp_{lg}$, so exchanging the two electrons of the pair $(\psi_\bk,T\psi_\bk)$ interchanges the valleys.
The pair has amplitude $\phi_{l\bg,\sigma}\phi^*_{l\bg',\sigma'}$ on the monolayer pair $(\bp_{lg},-\bp_{lg'})$, whose total momentum $\mathbf P=\mathbf Q_{lg'}-\mathbf Q_{lg}$ is a moir\'e reciprocal vector.
Since the monolayer interaction conserves $\mathbf P$, the projection of Eq.~\eqref{eq:shell} takes the form
\begin{align}
 A(\bk,\bk')&=\sum_{l,\mathbf P}
 \big(\Phi_{l\mathbf P}\,C\,\Phi^\dagger_{l\mathbf P}\big)_{\bk\bk'},
 \notag\\
 B(\bk,\bk')&=\sum_{l,\mathbf P}
 \big(\Phi_{l\mathbf P}\,C\,\Phi^{T}_{l,-\mathbf P}\big)_{\bk\bk'},
 \label{eq:AB}
\end{align}
for the intravalley block $A$ and the valley exchange block $B$, with
\begin{equation}
 (\Phi_{l\mathbf P})_{\bk a}=\sum_g\phi_{l\bg,\sigma}(\bk)\,
 \phi^*_{l,g+\mathbf P}(\bk)\,
 e^{i\bar\bp_{lg\mathbf P}(\bk)\cdot\bm\delta_a}.
 \label{eq:features}
\end{equation}
Here $g+\mathbf P$ denotes the plane wave displaced by $\mathbf P$, and $\bar\bp_{lg\mathbf P}=(\bp_{lg}+\bp_{l,g+\mathbf P})/2$ is the relative momentum of the monolayer pair.
The $\mathbf P=0$ terms reproduce the direct terms of Eq.~\eqref{eq:channelvertex}.
\par
In the real representation used here, the projected blocks $A$ and $B$ are real.
Every coupling allowed by $C_{6v}$ also commutes with $\bp\to-\bp$, which fixes the kernel on the combined Fermi surface $(K;K')$ to the form $\left(\begin{smallmatrix}A&B\\B&A\end{smallmatrix}\right)$.
The singlet and triplet are then exactly its valley-even and valley-odd sectors,
\begin{equation}
 V^M_s=\frac{\Omega_0}{\Omega_M}(A_s+B_s),\qquad
 V^M_t=\frac{\Omega_0}{\Omega_M}(A_t-B_t),
 \label{eq:sectors}
\end{equation}
which we solve separately on the $K$ points alone.
Here $A_\eta$ and $B_\eta$ are built from $C^\eta$, and the area ratio $\Omega_0/\Omega_M=4\sin^2(\theta/2)$ converts the vertex from the monolayer to the moir\'e unit cell.
For a coupling of definite parity $B_\eta=\pm A_\eta$, so that $\mathcal N=2\Omega_0/\Omega_M$ in Eq.~\eqref{eq:channelvertex}.
\par
\subsection{On-site penalty from umklapp pairs}
\label{app:umklapp}
Here we provide more detail on the distinct mechanisms of moir\'e reconstruction which alter the pairing symmetry. 
Since the onsite contribution of the interaction ($C^\eta_{00}$ of Eq.~\eqref{eq:shell}) 
is independent of the relative momentum, its contribution to $A$ for a given layer $l$ and pair momentum $\mathbf P$ takes the form 
$C^\eta_{00}M_{l\mathbf P}(\bk)M^*_{l\mathbf P}(\bk')$. 
Here $M_{l\mathbf P}=(\Phi_{l\mathbf P})_{\bk0}=\sum_g\phi_{l\bg,\sigma}\phi^*_{l,g+\mathbf P}$ is the Fourier component of the layer-$l$ density of $\psi_\bk$ at wave vector $\mathbf P$.

Since $M_{l,-\mathbf P}=M^*_{l\mathbf P}$, the same term enters $B$ and cancels in the triplet vertex of Eq.~\eqref{eq:sectors}, as required for a momentum-independent term in an odd scalar pairing channel.
For the singlet gap $\Delta(\bk)$ the energy cost is given as 
$C^s_{00}\sum_{l\mathbf P}|O_{l\mathbf P}|^2$, where $O_{l\mathbf P}=\sum_\bk\Delta(\bk)M_{l\mathbf P}(\bk)$ is the amplitude for the two electrons to share a site while the pair carries momentum $\mathbf P$.
For $\mathbf P=0$, $M_{l0}=\sum_g w_{lg}$ is invariant under $C_3$, and a gap with $\Delta(C_3\bk)=\omega^m\Delta(\bk)$, $\omega=e^{2\pi i/3}$, has $O_{l0}=0$ unless $m=0$.
In this sector, the $d$-wave has no on-site amplitude, as in the monolayer.
For $\mathbf P\neq0$, however, $C_3$ does not leave $M_{l\mathbf P}$ invariant but permutes the pair momenta, $M_{l,C_3\mathbf P}(C_3\bk)=M_{l\mathbf P}(\bk)$. 
The three amplitudes at $\mathbf P$, $C_3\mathbf P$, and
$C_3^2\mathbf P$ can therefore have equal, nonzero magnitudes
even for $m=\pm1$. Their phases encode the $d$-wave winding,
and their squared magnitudes add in the on-site energy.
In real space, this means two electrons can occupy the same site while the pair amplitude changes phase as that site shifts around the moir\'e unit cell center. 
This center-of-mass motion therefore gives the $d$-wave winding, forcing umklapp pairs to pay the on-site repulsion energetic cost. 
\par
\clearpage
\onecolumngrid
\begin{center}
{\large\bfseries Supplemental Material for\\
Twist-selected triplet pairing in dilute superconductors}
\end{center}
\twocolumngrid
\setcounter{section}{0}
\setcounter{figure}{0}
\setcounter{equation}{0}
\renewcommand{\thesection}{S\arabic{section}}
\renewcommand{\thefigure}{F\arabic{figure}}
\renewcommand{\theequation}{E\arabic{equation}}
\renewcommand{\theHsection}{si.\arabic{section}}
\renewcommand{\theHfigure}{si.\arabic{figure}}
\renewcommand{\theHequation}{si.\arabic{equation}}
\section{Electronic structure of monolayer ZrNCl}
\label{app:electronic}
\subsection{Structure and DFT}
We performed density functional theory (DFT) calculations using the Quantum ESPRESSO package~\cite{giannozzi2009quantum} (version 7.3.1), with scalar-relativistic projector augmented-wave (PAW) pseudopotentials with nonlinear core corrections from PSlibrary~\cite{dal2014pseudopotentials}, the Perdew-Burke-Ernzerhof exchange-correlation functional, and plane-wave kinetic-energy and charge-density cutoffs of $80$~Ry and $640$~Ry, respectively.
We relaxed the monolayer, including both lattice constants and atomic coordinates, on a $\Gamma$-centered $24\times24\times1$ k-point mesh with a force convergence threshold of $10^{-3}$~Ry/Bohr, yielding an in-plane lattice constant of $a=3.62$~\AA.
Self-consistent calculations used the same mesh and a convergence threshold of $10^{-8}$~Ry, and the non-self-consistent step used a $20\times20\times1$ mesh.
A calculation including spin-orbit coupling gives essentially unchanged low-energy bands, so we neglect it throughout.
For the commensurate bilayers, we fixed the in-plane lattice constant to that of the monolayer and relaxed each bilayer only along the out-of-plane direction.
We included van der Waals interactions between layers using the Grimme-D3 dispersion correction.
\par
The slab is taken from the $R\bar3m$ structure of ZrNCl, with $c=28.51$~\AA\ and Zr at the $6c$ position with $z=0.1207$.
The two Zr atoms of one Cl-Zr-N-N-Zr-Cl slab lie at the in-plane fractional positions $(0,0)$ and $(2/3,1/3)$, on the two sublattices of a honeycomb lattice, and are separated vertically by $(1/3-2z)c=2.62$~\AA.
\par
\subsection{Wannier model}
We constructed four Wannier functions with Wannier90~\cite{mostofi2014updated,Pizzi_2020}, using $d_{xy}$ and $d_{x^2-y^2}$ projections on each Zr atom (four orbitals per unit cell).
On each atom, the two Wannier functions form a doublet that transforms as the two-dimensional representation $E$ of the site symmetry.
We determine the unitary orbital representation $D_g$ from the hoppings by requiring $F(g\mathbf d)=D_gF(\mathbf d)D_g^\dagger$ for the hopping matrices $F(\mathbf d)$ along every bond vector $\mathbf d=\bR+\bm\tau_b-\bm\tau_a$.
This representation rotates the two orbitals of each doublet into one another under $C_3$.
We remove residual numerical asymmetry from the Wannier amplitudes by averaging $F(\mathbf d)\to|G|^{-1}\sum_gD_g^\dagger F(g\mathbf d)D_g$.
We write the Hamiltonian of Eq.~\eqref{eq:h0} in the periodic gauge, $h_{ab}(\bk)=\sum_{\bR}e^{i\bk\cdot \bR}t_{ab}(\bR)$, in which lattice vectors alone carry the Bloch phases.
Its eigenvectors $u_n(\bk)$, evaluated within a single spin sector, determine the scattering matrix elements between Fermi-surface states.
\par
\subsection{Active band}
The second band begins at $1.27$~eV, so for all chemical potentials considered here, $0.15\le\mu\le0.95$~eV, the Fermi surface consists of the active band alone (blue in Fig.~\ref{fig:bands}a).
In the rigid-band approximation this range corresponds to $0.015$-$0.25$ electrons per Zr, i.e.\ $x=0.015$-$0.25$ in Li$_x$ZrNCl, or $n\simeq2.6\times10^{13}$-$4.4\times10^{14}$~cm$^{-2}$ summed over spin and valley.
We write $E_F=\mu-\epsilon_{\min}$.
\par
Near the valley centers, the band is a trigonally warped paraboloid.
With $\bq=\bk-K$ and $\varphi_\bq$ measured from the $K$-$M$ direction,
\begin{equation}
 \epsilon(K+\bq)\simeq\epsilon_{\min}+\frac{\hbar^2q^2}{2m^*}-\beta q^3\cos3\varphi_\bq+\gamma q^4,
 \label{eq:warping}
\end{equation}
with $\hbar^2/2m^*=6.41$~eV\,\AA$^2$ ($m^*=0.59\,m_e$), $\beta=4.1$~eV\,\AA$^3$ and $\gamma=20$~eV\,\AA$^4$.
The cubic term gives the lowest-order anisotropy allowed by the threefold little group of $K$.
Because it is odd under $\bq\to-\bq$, the warping leaves pairing at zero total momentum intact: the partner of $K+\bq$ is $K'-\bq$, which has the same energy.
Intravalley pairs $(K+\bq,K-\bq)$, by contrast, are detuned by $2\beta q^3\cos3\varphi_\bq$, which disfavors pairing at finite momentum.
\par
\subsection{Orbital content and intervalley scattering}
Combined inversion and time reversal maps each valley onto itself and exchanges the two Zr atoms, so the Bloch state has equal weight on both.
In valley $K$, the doublet on one Zr enters purely in the chiral combination $d_+\propto d_{x^2-y^2}+id_{xy}$ and that on the other purely in $d_-$, with the roles exchanged in $K'$.
In our model, this chirality is exact at $K$ and holds to within $1\%$ throughout the pockets considered.
At the valley centers, an on-site total density therefore cannot scatter an electron between $K$ and $K'$, and intervalley scattering proceeds through the orbital quadrupoles of the $E$ doublet, which we retain in the pairing vertex; away from the centers, the density matrix element remains small.
Hund's coupling weakens the spin interaction in these quadrupolar channels, where it equals $U-J$, and strengthens it for the site densities, where it equals $U+J$ (Supplemental Material, Sec.~\ref{app:rpa}).
The leading spin mode at the intervalley wave vector is thus purely quadrupolar, with a Stoner factor of roughly one half at $\mu=0.9$~eV, compared with about $0.9$ for the staggered mode at zero wave vector (Supplemental Material, Sec.~\ref{app:interaction}).
This selection rule explains why the pockets at $K$ and $K'$ do not nest into an intervalley magnetic instability, and why the $E_g$ coupling comes almost entirely from scattering within a valley.
\par

\section{Interaction and multiorbital RPA calculation}
\label{app:rpa}
At the low densities reached in experiment, the Fermi energy falls below the phonon energies, and without retardation the $s$-wave pays the full on-site repulsion, making conventional phonon pairing less plausible~\cite{Nakagawa2021}.
Calculations support this, giving a $T_c$ of only a few kelvin from electron-phonon coupling alone~\cite{Heid2005}, as do experiments, where the small isotope effect and the rise of $T_c$ upon lowering the doping point to an electronic mechanism~\cite{Kasahara2015}.
Electronic correlations have been proposed to enhance the electron-phonon coupling enough to account for $T_c$~\cite{yin2013correlation} and for its rise at low doping~\cite{calandra2015universal}, but such pairing would still rely on the retardation that is lost in the dilute regime.
We therefore use an unretarded vertex, computed in the random-phase approximation (RPA)~\cite{Berk1966, Raghu2010} on a first-principles band structure, which contains the competition between the $d$- and $f$-wave channels.
In the monolayer, it favors the $d$-wave singlet, closely followed by the $f$-wave triplet, and we find that twisting reverses this order throughout the regime studied, as the general argument above predicts.
\subsection{Interaction form and strength}
The local Hubbard-Kanamori interaction on each Zr atom is
\begin{widetext}
\begin{equation}
 H_{\rm int}=\sum_i\Big[U\sum_a n_{ia\uparrow}n_{ia\downarrow}
 +U'\sum_{a\ne b}n_{ia\uparrow}n_{ib\downarrow}
 +(U'-J)\sum_{a<b,\sigma}n_{ia\sigma}n_{ib\sigma}
 -J\sum_{a\ne b}c^\dagger_{ia\uparrow}c_{ia\downarrow}
 c^\dagger_{ib\downarrow}c_{ib\uparrow}
 +J'\sum_{a\ne b}c^\dagger_{ia\uparrow}c^\dagger_{ia\downarrow}
 c_{ib\downarrow}c_{ib\uparrow}\Big],
 \label{eq:kanamori}
\end{equation} \end{widetext}
where $i$ labels Zr atoms and $a,b$ the two members of the doublet on atom $i$.
The terms, in order, are the intraorbital repulsion $U$, the interorbital repulsion between electrons of opposite and parallel spin, the Hund exchange $J$, and the pair hopping $J'$.
Equation~\eqref{eq:kanamorimatrices} gives the resulting spin and charge interaction matrices.
\par
We estimated the on-site interaction of the Zr doublet with the constrained random-phase approximation (cRPA)~\cite{Aryasetiawan2004}, in which the bare Coulomb integrals of the Wannier orbitals are screened by all transitions except those within the target bands.
The bare and constrained-RPA Coulomb integrals of the Wannier functions were computed with CoQui~\cite{Yeh2023, Yeh2024}.
Writing the polarization as $P=P_d+P_r$, where $P_d$ contains only the transitions within the target bands, the partially screened interaction and its on-site matrix elements are
\begin{equation}
\begin{split}
 W_r(\omega)&=\big[1-vP_r(\omega)\big]^{-1}v,\\
 U_{abcd}&=\langle w_aw_b|W_r(\omega=0)|w_cw_d\rangle,
\end{split}
\label{eq:crpa}
\end{equation}
with $v$ the bare Coulomb interaction and $w_a$ the Wannier functions, so that $U=U_{aaaa}$, $U'=U_{abab}$ and $J=U_{abba}$ for $a\ne b$ on the same Zr.
The resulting parameters closely obey the Kanamori relations $U'=U-2J$ and $J'=J$, with $U\approx3$~eV and $J\approx0.1U$, whereas the unscreened integrals give $U\approx10$~eV.
\par
The cRPA value should, however, be regarded as a lower estimate of the effective interaction.
It omits vertex corrections to the screening by the other bands, which cause the cRPA to overscreen~\cite{Honerkamp2018}, and its static limit neglects the rise of the partially screened interaction toward the bare value at high frequency.
The bare value, on the other hand, is a strict upper bound.
We fix $U$ between these bounds in Sec.~\ref{app:interaction}.
\par
\subsection{Random-phase approximation}
\label{sec:RPA}
The RPA extends the second-order Kohn-Luttinger vertex to the exchange of spin and charge fluctuations~\cite{Berk1966, Raghu2010}.
We evaluate the bare susceptibility through the Lindhard function
\begin{equation}
\label{eq:Lindhard}
    \begin{split}
    \chi^0_{abcd}(i\Omega_n,\bq)={}&-\frac{k_BT}{N}\sum_{\bk,\omega_m}G_{ac}(i\omega_m,\bk)\\
    &\times G_{db}(i\Omega_n+i\omega_m,\bk+\bq)
    \end{split}
\end{equation}
where $G_{ac}(i\w_m,\bk)$ is the non-interacting Green's function, a matrix in the composite orbital and sublattice index.
We retain only the static component, $\Omega_n=0$.
Treating $\chi^0$ as a matrix in the index pairs $(ab)$ and $(cd)$, we sum the bubble diagrams to obtain the spin and charge responses without spin-orbit coupling,
\begin{align}
 \chi^s(\bq)&=[1-\chi^0(\bq)U^s]^{-1}\chi^0(\bq),\notag\\
 \chi^c(\bq)&=[1+\chi^0(\bq)U^c]^{-1}\chi^0(\bq),
 \label{eq:rpa}
\end{align}
where $U^s$ and $U^c$ are the spin and charge interaction matrices that follow from Eq.~\eqref{eq:kanamori}~\cite{Altmeyer2016}.
The RPA remains stable as long as the largest eigenvalue of $\chi^0(\bq)U^s$, the Stoner factor of Eq.~\eqref{eq:stoner}, stays below one, which limits our choice of $U$.
\par
Spin and charge fluctuations mediate an interaction that adds to the bare repulsion.
Projected onto singlet and triplet Cooper pairs, it gives
\begin{align}
 \Gamma^s(\bq)&=\tfrac12(U^s+U^c)+\tfrac32U^s\chi^s(\bq)U^s-\tfrac12U^c\chi^c(\bq)U^c,\notag\\
 \Gamma^t(\bq)&=\tfrac12(U^c-U^s)-\tfrac12U^s\chi^s(\bq)U^s-\tfrac12U^c\chi^c(\bq)U^c,
 \label{eq:vertices}
\end{align}
where the factor of three in the singlet channel counts the three components of the exchanged spin fluctuations.
\par
\subsection{Stoner factor and choice of the interaction strength}
\label{app:interaction}
For the pairing problem, the relevant measure of the interaction is its distance from the magnetic instability rather than $U$ itself.
We characterize this by the Stoner factor, defined from the eigenmodes $\phi_n(\bq)$ of the matrix that the RPA inverts in Eq.~\eqref{eq:rpa},
\begin{equation}
\begin{gathered}
 \chi^0(\bq)\,U^s\,\phi_n(\bq)=\alpha_n(\bq)\,\phi_n(\bq),\\
 \alpha(\bq)=\max_n\alpha_n(\bq),
 \qquad
 \alpha=\max_{\bq}\alpha(\bq).
\end{gathered}
 \label{eq:stoner}
\end{equation}
Here $\chi^0$ is the bare susceptibility of Eq.~\eqref{eq:Lindhard}, which is the same for spin and charge, and the spin character enters through $U^s$.
The RPA spin susceptibility of Eq.~\eqref{eq:rpa} has the same eigenmodes, $\chi^s(\bq)\,U^s\phi_n=[\alpha_n/(1-\alpha_n)]\,\phi_n$, so it diverges in mode $n$ as $\alpha_n\to1$.
The condition $\alpha\to1$ therefore marks the magnetic instability, and the eigenvector $\phi_n$ identifies the orbital and sublattice structure of the fluctuation.
For a single band, Eq.~\eqref{eq:stoner} reduces at $\bq=0$ to the Stoner criterion $\alpha=UN(E_F)$, with $N(E_F)$ the density of states per spin.
The Stoner factor of a single channel, such as the site spin densities or the orbital quadrupoles, is the largest eigenvalue of $P^\dagger\chi^0(\bq)P\,P^\dagger U^sP$, where the columns of $P$ span that channel.
\par
\begin{figure}[!tbp]
    \centering
    \includegraphics[width=0.9\linewidth]{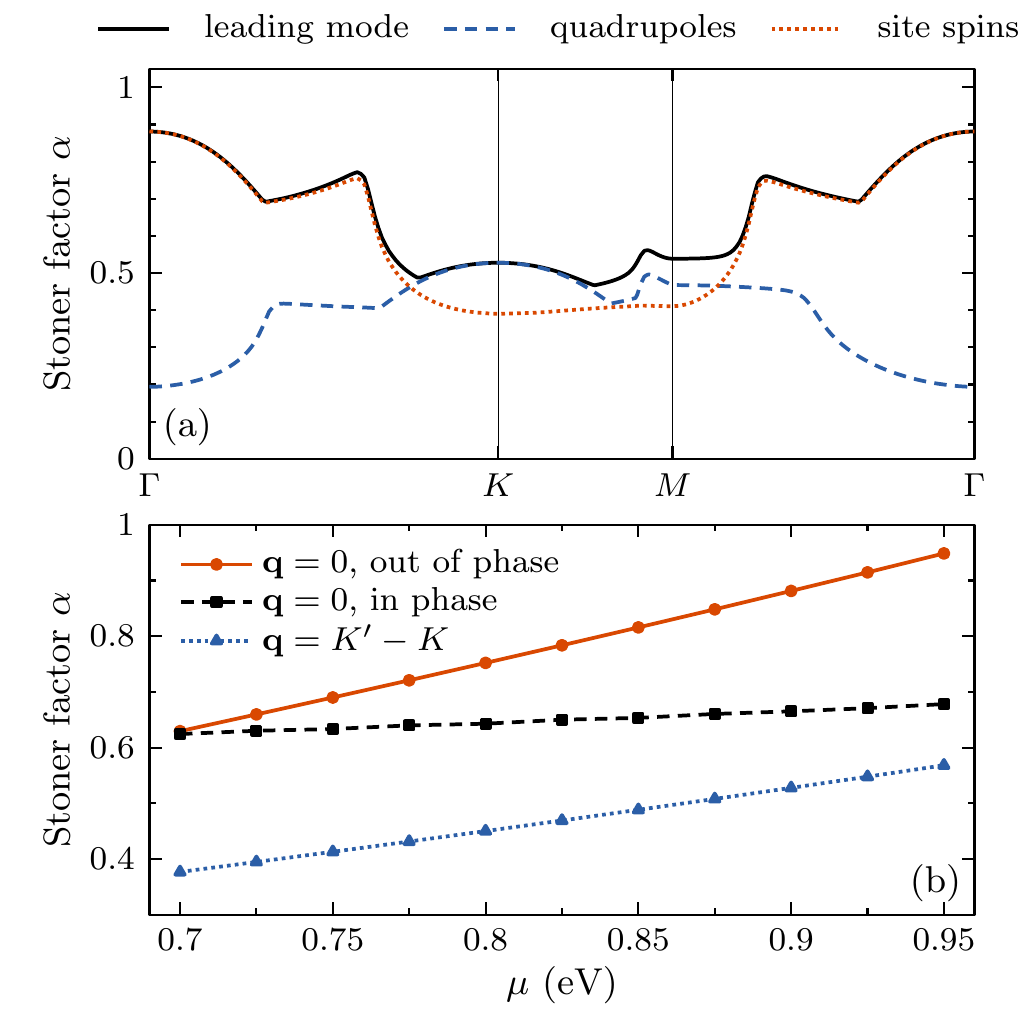}
\caption{Spin Stoner factor $\alpha$ of monolayer ZrNCl, for $U=6.5$~eV and $J=U/4$.
(a) Along $\Gamma$-$K$-$M$-$\Gamma$ at $\mu=0.9$~eV: the leading mode (solid), the orbital-quadrupole channel alone (dashed), and the site spin densities of the two Zr atoms alone (dotted); the leading mode follows the larger of the two restricted channels.
(b) Versus chemical potential, at $\bq=0$ for the site spin density out of phase between the two Zr atoms (solid), which is the leading mode, and for the in-phase, ferromagnetic one (dashed), and at the intervalley wave vector $K'-K$ (dotted), where the leading mode is purely quadrupolar.}
    \label{fig:stoner}
\end{figure}

At every filling we consider, $\alpha$ is largest at $\bq=0$ in the site-spin channel that is out of phase between the two Zr atoms, where it is set by the eigenvalue $U+J$ of $U^s$, and it grows with filling as the density of states at the Fermi level increases.
Figure~\ref{fig:stoner} compares the Stoner factor of this mode with that of the in-phase, ferromagnetic channel at $\bq=0$ and with the leading mode at the intervalley wave vector $K'-K$ (Fig.~\ref{fig:stoner}b).
Along the high-symmetry lines (Fig.~\ref{fig:stoner}a), the leading mode changes character, from the site spin densities near $\Gamma$ to the orbital quadrupoles near $K$, so the scalar peak at $\bq=0$ does not by itself identify the fluctuation.
The two $\bq=0$ channels are nearly degenerate at the lowest filling shown, and only the out-of-phase one grows as the filling increases.
\par
Between the cRPA and bare bounds, we take $U=6.5$~eV with $J=U/4$, a moderate interaction for which the normal state remains paramagnetic at every filling, with $\alpha$ rising from about one half in the dilute limit to $0.95$ at $\mu=0.95$~eV.
This places the monolayer close to, but on the paramagnetic side of, a uniform magnetic instability in which the two Zr atoms of a slab carry opposite moments, consistent with the absence of magnetic order in experiment.
This value is comparable to the on-site part of a gate-screened Coulomb interaction $V(\bq)=(2\pi e^2/\epsilon q)\tanh(qd)$ averaged over the Bz, roughly $15/\epsilon$~eV for any realistic gate distance, and so corresponds to a modest dielectric screening $\epsilon\approx2$-$3$.
It is also close to the largest value that remains below the RPA spin instability at every filling we consider, which occurs at $\bq=0$ with a critical $U$ of $6.85$~eV at $\mu=0.95$~eV.
\par
In runs at fixed $J/U$ with $U$ between $4.5$ and $6.5$~eV, $\lambda$ grows faster than $U^2$, roughly as $U^2/(1-\alpha)$, and most steeply at high filling, where $\alpha$ approaches one.
The leading singlet is the $E_g$ state for every $U$ and filling, while the $A_{1u}$ triplet approaches it only near the instability.
At smaller $U$ the leading triplet is $A_{2u}$, or $E_u$ at low filling.
Because $\alpha$ depends on $U+J$, the smaller cRPA ratio $J/U$ moves a given Stoner factor to a somewhat larger $U$ and does not change these conclusions.
\par
\subsection{Bilinear basis}
We represent the effective interaction in orthonormal Hermitian matrices $M_p$, with $\Tr(M_p^\dagger M_q)=\delta_{pq}$, and define
\begin{equation}
 O_p(\bq)=\sum_{\bk,ab,\sigma}(M_p)_{ab}
 c^\dagger_{\bk+\bq,a\sigma}c_{\bk,b\sigma}.
\end{equation}
The span must contain the interaction and every matrix $D_g^\dagger M_pD_g$ generated by a crystal operation.
Starting from orbital densities, we add the required off-diagonal operators,
\begin{equation}
 X_{ab}=\frac{E_{ab}+E_{ba}}{\sqrt2},\qquad
 Y_{ab}=\frac{i(E_{ab}-E_{ba})}{\sqrt2}.
\end{equation}
For the four-orbital model with an $E$ doublet on each of two Zr sites, the complete on-site Hermitian basis has eight members.
Closure from densities alone gives six and omits the two orbital-current operators.
Interactions in those channels require the larger basis.
\par
We transform an interaction tensor $V_{l_1l_2l_3l_4}$, with particle-hole pairs $(l_1l_2)$ and $(l_3l_4)$, into this basis through
\begin{equation}
 V_{pq}=\sum_{l_1l_2l_3l_4}(M_p^*)_{l_1l_2}V_{l_1l_2l_3l_4}(M_q)_{l_3l_4},
 \label{eq:projectvertex}
\end{equation}
which for $M_p=E_{aa}$ returns the density-density entries $V_{aabb}$.
For the Kanamori interaction of Eq.~\eqref{eq:kanamori}, the matrices are block diagonal in the Zr atoms.
On each atom, in the frame $(E_{aa},E_{bb},X_{ab},Y_{ab})$,
\begin{align}
 U^s&=\begin{pmatrix}U&J&0&0\\J&U&0&0\\0&0&U'+J'&0\\0&0&0&J'-U'
 \end{pmatrix},\notag\\
 U^c&=\begin{pmatrix}U&2U'-J&0&0\\2U'-J&U&0&0\\0&0&2J-U'+J'&0\\
 0&0&0&U'-2J+J'\end{pmatrix}.
 \label{eq:kanamorimatrices}
\end{align}
We choose the convention so that a single-orbital Hubbard model has $U^s=U^c=U$ and a density interaction $Vn_an_b$ has $U^s_{ab}=0$ and $U^c_{ab}=2V$.
The numerical basis differs from this frame by an orthogonal rotation within the closed span.
The density block is the familiar one, while the Hund coupling $J$ is the only interorbital spin interaction between densities, and the interorbital charge interaction is $2U'-J$.
The exchange and pair hopping appear only in the interorbital bilinears, so a density-only basis cannot represent them.
With $U'=U-2J$ and $J'=J$, the eigenvalues of $U^c$ are $3U-5J$ for the total density, $5J-U$ for the doublet of orbital quadrupoles $(E_{aa}-E_{bb},X_{ab})$, and $U-3J$ for the orbital current $Y_{ab}$.
The eigenvalues of $U^s$ are $U+J$, $U-J$, and $3J-U$ for the same three channels.
At $J=U/4$ the orbital-current component of the spin interaction is therefore negative, equal to $-J$, so spin fluctuations in that channel are suppressed rather than enhanced.
\par
\subsection{Numerical evaluation}
In this basis, with $G(\bk,i\omega_n)=[i\omega_n+\mu-h(\bk)]^{-1}$, the bubble of Eq.~\eqref{eq:Lindhard} becomes, per spin,
\begin{align}
 \chi^0_{pq}(\bq,i\Omega_m)={}&-\frac{k_BT}{N_k}\sum_{\bk,n}
 \Tr\big[M_pG(\bk,i\omega_n)\notag\\[-2pt]
 &\hspace{35pt}\times M_qG(\bk+\bq,i\omega_n+i\Omega_m)\big].
 \label{eq:bubble}
\end{align}
The trace includes all retained orbitals.
We transform the interaction matrices $U^s$ and $U^c$ into the same basis before applying Eq.~\eqref{eq:rpa}.
We store $-U^c$ in the density channel and $U^s$ in each of the three spin channels of a single $4d\times4d$ matrix $\mathcal V$, where $d=8$ is the number of bilinears $M_p$, so that one ladder, $\mathcal V+\mathcal V\chi^0(1-\mathcal V\chi^0)^{-1}\mathcal V$, reproduces both lines of Eq.~\eqref{eq:rpa}.
We evaluate Eq.~\eqref{eq:bubble} with the TRIQS library~\cite{Parcollet2015} in imaginary time, using a discrete Lehmann representation of the Green's function, with accuracy $10^{-12}$ and real-frequency cutoff $20$~eV, at $\beta=50$~eV$^{-1}$, and retain $\Omega_m=0$.
We contract onto the $M_p$ over the full momentum mesh.
\par
For a cell with two inequivalent sites, $\chi^0_{pq}(\bq)$ is not symmetric in $p$ and $q$, and its orientation must match the other ingredients.
For an interaction written as $\frac12\sum_{pq\bq}V_{pq}(\bq)O_p(-\bq)O_q(\bq)$ and the form factors of Eq.~\eqref{eq:bandvertex} evaluated at $\bq=\bk-\bk'$, the ladder requires the correlation function of $O_p(-\bq)$ with $O_q(\bq)$.
The opposite orientation, $[\chi^0(\bq)]^T$, yields a kernel that is covariant only under the operations that do not displace one sublattice by a lattice vector.
It breaks $C_3$ and splits every $E$ doublet.
\par

\section{Linearized gap equation}
\label{Gorkov}
The band vertex of Eq.~\eqref{eq:bandvertex} appears in the mean field gap equation
\begin{equation}
    \Delta_{\bk}
    = - \sum_{\bk'} V_\eta(\bk,\bk')
      \langle c_{-\bk'\sigma'} c_{\bk'\sigma} \rangle,
    \label{eq:meanfield}
\end{equation}
which we linearize at the onset of pairing, where $\Delta_\bk$ is infinitesimal.
We start from the Nambu-Gor'kov Green's function
\begin{equation}
    \hat{G}^{-1}(i\w_n,\bk)
    = i\w_n \hat{\tau}_0
      - \varepsilon_{\bk} \hat{\tau}_3
      - \operatorname{Re}\Delta_{\bk} \hat{\tau}_1
      + \operatorname{Im}\Delta_{\bk} \hat{\tau}_2 ,
\end{equation}
where $\varepsilon_\bk$ is the normal state dispersion of the active band from Eq.~\eqref{eq:h0}, measured from the chemical potential.
Its anomalous component is
\begin{equation}
    F(i\w_n,\bk)
    = \frac{\Delta_{\bk}}{\w_n^2 + E_{\bk}^2},
    \qquad
    E_{\bk} = \sqrt{\varepsilon_{\bk}^2 + |\Delta_{\bk}|^2}.
\end{equation}
Substituting it into the mean field definition of Eq.~\eqref{eq:meanfield} gives
\begin{equation}
    \Delta_{\bk}
    = - k_BT \sum_{\w_n} \sum_{\bk'}
      V_{\bk\bk'}
      \frac{\Delta_{\bk'}}{\w_n^2 + E_{\bk'}^2},
\end{equation}
with $V_{\bk\bk'}=V_\eta(\bk,\bk')$.
The Matsubara sum evaluates to
\begin{equation}
    k_BT \sum_{\w_n}
    \frac{1}{\w_n^2 + E_{\bk'}^2}
    = \frac{1}{2E_{\bk'}}\tanh\!\left( \frac{E_{\bk'}}{2k_BT} \right),
\end{equation}
so the gap equation becomes
\begin{equation}
    \Delta_{\bk}
    =
    - \sum_{\bk'}
      V_{\bk\bk'}
      \frac{\Delta_{\bk'}}{2 E_{\bk'}}
      \tanh\!\left( \frac{E_{\bk'}}{2k_BT} \right).
\label{eq:gap}
\end{equation}
At the onset of pairing, $\Delta_\bk$ is infinitesimal, and the equation can be linearized by replacing $E_\bk$ with $|\varepsilon_\bk|$.
We then convert the momentum sum into a sum over Fermi surface points and an integral over energy,
\begin{equation}
    \sum_{\bk'} \longrightarrow
        \sum_{\bk' \in \mathrm{FS}} \int d\varepsilon \, \rho_{\bk'}(\varepsilon),
\end{equation}
where $\rho_{\bk'}(\varepsilon)$ is the density of states carried by the Fermi surface point $\bk'$.
Assuming that the interaction depends only on the Fermi surface positions and acts within an energy window $|\varepsilon|\le \Omega_c$, we obtain
\begin{equation}
\Delta_{\bk}=-\sum_{\bk' \in \mathrm{FS}} V_{\bk\bk'} \Delta_{\bk'} \int_{-\Omega_c}^{\Omega_c} d\varepsilon\, \rho_{\bk'}(\varepsilon)\,\frac{\tanh(\varepsilon/2k_BT)}{2\varepsilon}.
\end{equation}
If the density of states is approximately constant near the Fermi level, $\rho_{\bk'}(\varepsilon) \simeq \rho_{\bk'}$, the energy integral gives
\begin{equation}
    \Delta_{\bk}=-\sum_{\bk' \in \mathrm{FS}} V_{\bk\bk'} \rho_{\bk'} \ln\!\left(\frac{1.13 \Omega_c}{k_BT}\right) \Delta_{\bk'} .
\label{Gap_Equation}
\end{equation}
Comparing with Eq.~\eqref{eq:lge}, a nontrivial solution first appears when $\lambda_\alpha\ln(1.13\Omega_c/k_BT_{\rm pair})=1$ for the largest eigenvalue.
In the dilute regime, the band bottom instead cuts off the lower end of the window, which requires the truncated energy window described in Supplemental Material, Sec.~\ref{app:dilute}.

\par

To label the solutions, we decompose each eigenvector $\Delta_\alpha$ of Eq.~\eqref{eq:lge} into irreducible representations $\Gamma$ of the point group $G$ using the projection weights
\begin{equation}
 W_\Gamma(\Delta)=\frac{d_\Gamma}{|G|\,\|\Delta\|^2}\sum_{g\in G}
 \chi_\Gamma(g)^*\sum_i\Delta_i^*\,\Delta(g^{-1}\bk_i),
 \label{eq:irrepweight}
\end{equation}
where $d_\Gamma$ and $\chi_\Gamma$ are the dimension and character of $\Gamma$.
For a set of Fermi surface points closed under $G$, the weights of all representations sum to one.
We use the point group $G=D_{3d}$ and label each eigenvector by the representation with the largest weight.
\par
\section{Density dependence and pairing onset}
\label{app:dilute}
The pairing eigenvalue $\lambda$ and the available energy window both contribute to the density dependence of the pairing onset.
We distinguish the microscopic RPA calculation, performed at fixed $U$, from a phenomenological fit at fixed dimensionless coupling $\lambda$.
We also compare with a fixed Fermi-surface-normalized interaction strength $\widehat g$, for which $\lambda(n)=-\widehat g N(E_F)$.
\par
\begin{figure}[!tbp]
    \centering
    \includegraphics[width=0.9\linewidth]{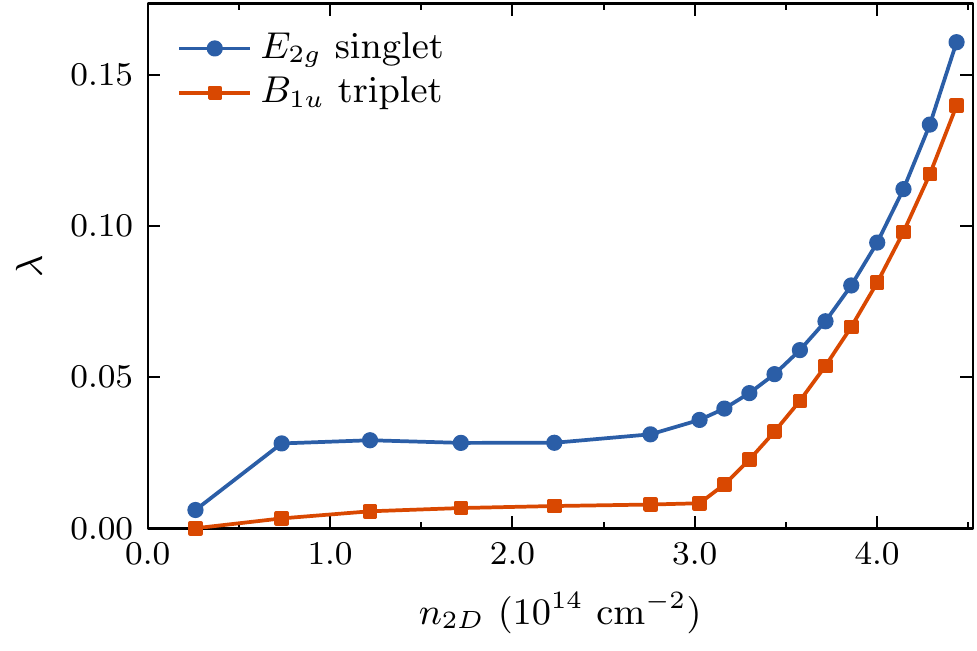}
\caption{Pairing eigenvalues of the $E_g$ $d$-wave singlet and $A_{1u}$ $f$-wave triplet as a function of monolayer carrier density, at fixed $U$.
The linearized equation determines the $E_g$ doublet but not its chirality.}
    \label{fig:monolayer_Tc}
\end{figure}
\subsection{Fixed parent interaction in the moir\'e bands}
To separate the effect of the moir\'e bands from that of the interaction, we keep only the $A_{1u}$ channel of the RPA vertex on the shell of Eq.~\eqref{eq:shell}.
We normalize its form factor on the monolayer Fermi surface at $\mu=0.85$~eV ($n=3.9\times10^{14}$~cm$^{-2}$) and fix its strength so that the monolayer pairs at $15$~K there, which gives $\lambda=0.148$.
This interaction is then held fixed and projected onto the moir\'e bands with Eq.~\eqref{eq:sectors}.
At fixed filling it roughly doubles between $6^\circ$ and $3^\circ$, and it approaches one near the vHs.
Giving the $E_g$ singlet the same reference monolayer strength yields a projected coupling about two orders of magnitude below the triplet over this angle range.
Their separation decreases as the angle grows, consistent with the relative $(ak_\theta)^2$ form-factor suppression.
\par
\begin{figure}[!tbp]
    \centering
    \includegraphics[width=0.95\linewidth]{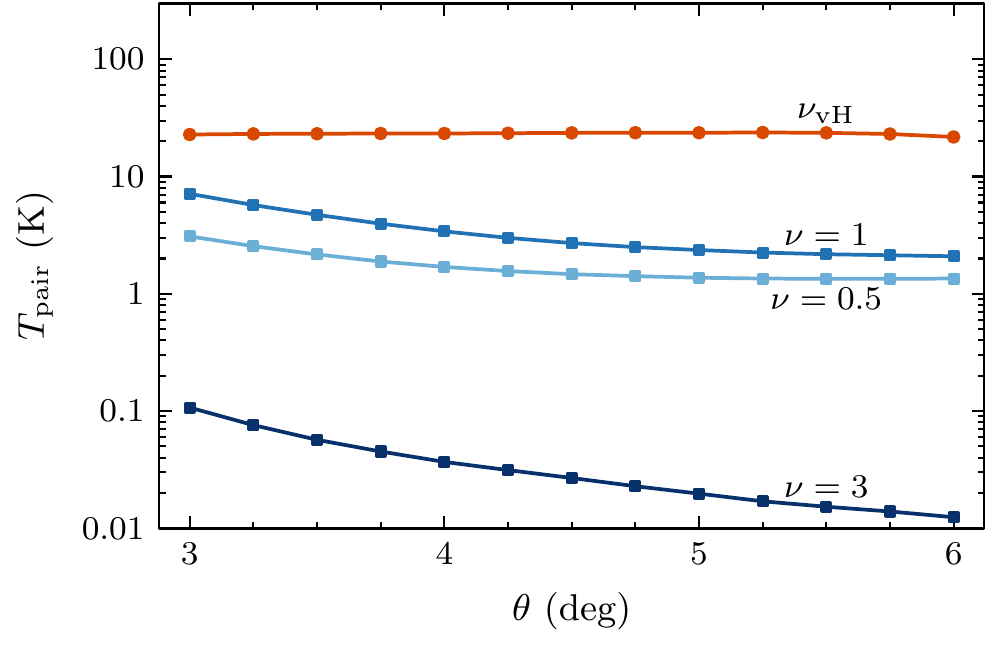}
\caption{Pairing onset of the $A_{1u}$ triplet as a function of twist angle, with the first-principles vertex and an interaction acting within $15$~meV of the Fermi level, at the vHs of the lowest moir\'e band (red) and at fixed fillings $\nu=0.5$, $1$ and $3$ (blue).}
    \label{fig:fixed_g_twist}
\end{figure}
\subsection{Interaction window for the moir\'e onset}
We estimate the pairing onset from $\lambda L(T_{\rm pair})=1$, with a fixed interaction cutoff $\Omega_c=15$~meV about the Fermi level, consistent with the spin-fluctuation scale near the Stoner instability.
This cutoff is distinct from the active-band width $W$.
For $E_F\geq\Omega_c$, the calculation uses the symmetric Cooper integral over $|\xi|\leq\Omega_c$.
For $E_F<\Omega_c$, it uses Eq.~\eqref{eq:LT} with an upper energy $E_c=E_F+\Omega_c$ measured from the band bottom, retaining the dilute-band chemical-potential shift.
Thus, the plotted estimates truncate the interaction window at the band bottom and use an effective constant-DOS continuation over the remaining window; they do not impose an additional cutoff at the moir\'e band top.
The Fermi-surface eigenvalues include the numerically resolved van Hove enhancement, while the energy integral neglects the DOS variation within the window.
These are pairing-scale estimates, rather than a calculation of the two-dimensional phase-ordering temperature.
\par
With the RPA vertex, this procedure gives about $20$~K near the vHs for angles between $3^\circ$ and $6^\circ$, and an onset that grows as the twist decreases at fixed filling (Fig.~\ref{fig:fixed_g_twist}).
Varying $\Omega_c$ between $10$ and $20$~meV changes these estimates by about thirty percent without changing either trend.
The calibrated interaction of the previous subsection roughly doubles these onsets.
\par
\subsection{Interaction strength and density dependence}
\label{sec:experimental_comparison}
For a separable interaction $V_\alpha=g_\alpha f_\alpha f_\alpha^*$, a fixed lattice form factor gives $\lambda_\alpha=-g_\alpha N(E_F)\langle|f_\alpha|^2\rangle_{\FS}$.
With Fermi-surface-normalized form factors,
\begin{equation}
\widehat f_\alpha=\frac{f_\alpha}{\sqrt{\langle|f_\alpha|^2\rangle_{\FS}}},\qquad
\lambda_\alpha(n)=-\widehat g_\alpha N(E_F),
\end{equation}
where $N(E_F)=\sum_i\rho_i$ and $\langle|f_\alpha|^2\rangle_{\FS}=\sum_i\rho_i|f_\alpha(\bk_i)|^2/N(E_F)$.
Holding $\widehat g_\alpha$ fixed removes the form-factor contribution to the density dependence but retains the DOS variation; it does not fix $\lambda$.
Both prescriptions are phenomenological and distinct from the fixed-$U$ RPA calculation.
\par
The RPA coupling has two regimes (Fig.~\ref{fig:monolayer_Tc}).
Below about $3\times10^{14}$~cm$^{-2}$ the $E_g$ coupling is nearly independent of density, $\lambda\approx0.03$.
Above it, $\lambda$ rises steeply as the spin fluctuations approach the $\bq=0$ Stoner instability (Supplemental Material, Sec.~\ref{app:interaction}), and the RPA onset rises by many orders of magnitude across the gated range, much more steeply than the measured $T_c$, which varies by only a few kelvin between $1$ and $5\times10^{14}$~cm$^{-2}$~\cite{Saito2015}.
A fixed FS-normalized strength $\widehat g$ removes the growth of the form factor but keeps the rise of $N(E_F)$ at high density, and still fits the EDLT points poorly, with an RMS error of several kelvin.
\par
\begin{figure}[!tbp]
    \centering
    \includegraphics[width=0.95\linewidth]{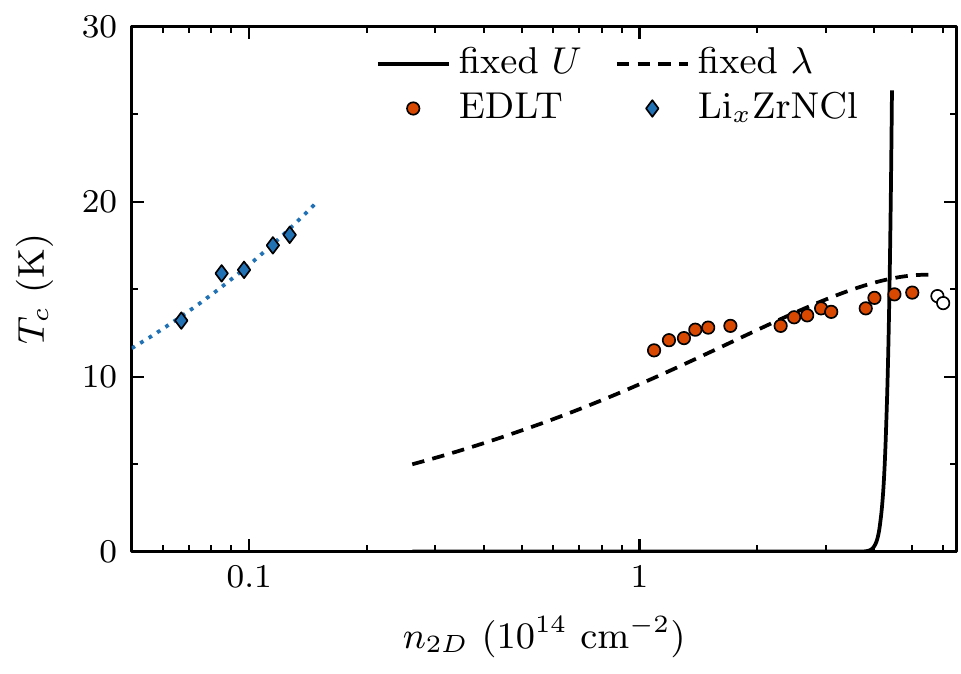}
\caption{Measured $T_c$ of ion-gated ZrNCl (EDLT, circles) from Ref.~\cite{Saito2015} and dilute Li$_x$ZrNCl ($x<0.01$, diamonds) from Ref.~\cite{Nakagawa2021}, compared with calculated pairing onsets.
Black solid: the $E_g$ RPA singlet at fixed $U=6.5$~eV, without a fit.
Black dashed: a fixed-$\lambda$ fit ($\lambda\approx0.148$) to the filled EDLT points.
The fit excludes open points, which lie outside the computed density range.
Blue dotted: a separate fixed-$\lambda$ fit ($\lambda=0.1969$) to the dilute points, with $E_F$ extrapolated linearly to zero at $n=0$.
This gives $T_{\rm pair}\propto\sqrt n$ in the degenerate dilute limit.}
    \label{fig:dilute}
\end{figure}

The plateau, by contrast, already has the density dependence of a fixed $\lambda$, which describes the measured $T_c$ well (Fig.~\ref{fig:dilute}), but its magnitude is about five times smaller than the $\lambda\approx0.15$-$0.2$ required by the measured transition temperatures.
Two readings are consistent with this.
The effective interaction may be fixed relative to the Fermi surface, so that $\lambda$ stays constant as the pockets grow, and the rise near the Stoner instability is cut off by effects beyond the RPA, such as the mass renormalization from the same spin fluctuations.
Alternatively, the RPA captures the density dependence of the screened repulsion, but not the full strength of the attraction, and a further, nearly density-independent contribution from phonons or the interband mechanism of Ref.~\cite{crepel2021new,Crepel2021spintriplet,crepel2022unconventional} raises $\lambda$ to realistic values.
Increasing $U$ alone does not achieve this, since it raises the plateau but steepens the rise toward the Stoner instability even more.
We therefore use a fixed $\lambda$, fitted rather than computed, as the phenomenological benchmark in Fig.~\ref{fig:dilute}.
Its density dependence enters only through $E_F$ in the Cooper integral, whose low-temperature limit is
\begin{equation}
 k_BT_{\rm pair}\simeq1.13\sqrt{E_F(W-E_F)}\,e^{-1/\lambda}.
 \label{eq:tpair}
\end{equation}
For $E_F\ll W$ in a parabolic band, this reduces to $T_{\rm pair}\propto\sqrt n$.
This behavior describes the rising low-density side of the dome in Ref.~\cite{Nakagawa2021}, not the rise of $T_c$ upon reducing density at higher doping~\cite{Taguchi2006, Kasahara2015}.
The phenomenological comparison tests the density dependence without assigning a microscopic pairing mechanism.
\par
The moir\'e bands also bring the pairing and Fermi-energy scales closer, suggesting access to the BCS-BEC crossover observed in gated ZrNCl~\cite{Nakagawa2021}.
At $\theta=3^\circ$, the vHs corresponds to roughly $3\times10^{12}$~cm$^{-2}$, a few times below the most dilute superconducting samples of Ref.~\cite{Nakagawa2021}, and the lowest band is about $15$~meV wide.
Our model omits long-range Coulomb interactions, which grow increasingly important at small angles, making the larger angles considered here the more controlled setting.
\par
\subsection{Cooper integral and the dilute limit}
Linearizing Eq.~\eqref{eq:gap} and taking the interaction to depend only on Fermi-surface positions separates the pairing kernel from its energy integral.
For a constant DOS and an interaction acting between the band bottom and an energy $E_c$ above it,
\begin{equation}
 L(T)=\frac12\int_0^{E_c}d\epsilon\,
 \frac{\tanh[(\epsilon-\tilde\mu)/2k_BT]}{\epsilon-\tilde\mu},
 \label{eq:LT}
\end{equation}
where $E_F=\mu-\epsilon_{\min}$ and $\tilde\mu(T)=k_BT\ln(e^{E_F/k_BT}-1)$.
This chemical-potential formula uses a constant-DOS band with no thermally relevant upper edge.
For the monolayer estimates we set $E_c=W$, the active-band width; the moir\'e estimates use the effective window specified above.
The numerical estimates solve the integral without using its low-temperature asymptote.
\par
For $k_BT\ll E_F$, the chemical-potential shift is exponentially small, so $\tilde\mu\simeq E_F$ and
\begin{equation}
 L(T)=\int_{-E_F}^{E_c-E_F}\frac{d\xi}{2\xi}\tanh\frac{\xi}{2k_BT}.
 \label{eq:cl_L}
\end{equation}
The integrand is even.
Defining $F(A)=\int_0^A dy\,\tanh y/y$, we obtain
\begin{equation}
 L=\tfrac12F\!\left(\frac{E_F}{2k_BT}\right)
 +\tfrac12F\!\left(\frac{E_c-E_F}{2k_BT}\right).
 \label{eq:cl_fold}
\end{equation}
For $A\gg1$, integration by parts gives
\begin{equation}
 F(A)\simeq\ln A-\int_0^\infty dy\,\ln y\,\mathrm{sech}^2y
 =\ln\frac{4e^{\gamma_E}A}{\pi}.
\end{equation}
Thus
\begin{equation}
 \int_0^E d\xi\,\frac{\tanh(\xi/2k_BT)}{\xi}
 \simeq\ln\frac{1.13E}{k_BT},
 \label{eq:cl_bcslog}
\end{equation}
where $1.13$ approximates $2e^{\gamma_E}/\pi$.
Applying this result to both sides of the Fermi level and solving $\lambda L(T_{\rm pair})=1$ yields
\begin{equation}
 k_BT_{\rm pair}\simeq1.13\sqrt{E_F(E_c-E_F)}\,e^{-1/\lambda}.
 \label{eq:cl_tpair}
\end{equation}
This requires $k_BT_{\rm pair}$ to be small compared with both $E_F$ and $E_c-E_F$.
Setting $E_c=W$ gives Eq.~\eqref{eq:tpair}.
At fixed $\lambda$ and $E_F\ll W$, it reduces to $T_{\rm pair}\propto\sqrt{E_F}\propto\sqrt n$.
For a Fermi-centered interaction window with $E_F<\Omega_c$, setting $E_c=E_F+\Omega_c$ instead gives the prefactor $1.13\sqrt{E_F\Omega_c}$.
For $E_F\geq\Omega_c$ and distant band edges, the symmetric window gives the usual $1.13\Omega_c$ prefactor.
\par
\end{document}